\documentclass[11pt]{article}
\usepackage[journal=jquant,stage=submission,logging=stdout]{jsty3-author}
\DraftwatermarkOptions{stamp=false}

\pdfoutput=1

\usepackage{mathtools,bm}
\usepackage{booktabs}
\usepackage{adjustbox}
\usepackage{comment}

\newcommand{\Mfnl}{M_{2}^{\textrm{FNL}}}
\newcommand{\MfnlA}[1]{M_{#1}^{\textrm{FNL}}}
\newcommand{\bfnl}{\beta_{\textrm{FNL}}}
\newcommand{\Bfnl}{B_{\textrm{FNL}}}
\providecommand{\Tr}{}\renewcommand{\Tr}{\operatorname{Tr}}
\providecommand{\tr}{\operatorname{tr}}

\newcommand{\K}{\mathrm{K}}
\DeclareMathOperator{\arccosh}{arccosh}

\newcommand{\mm}{\mathfrak{m}}
\newcommand{\GA}{\Gamma_{\!A}}
\newcommand{\Dnl}{D_{\textrm{NL}}}
\newcommand{\thch}[2]{\big[\begin{smallmatrix}#1\\ #2\end{smallmatrix}\big]}
\newcommand{\Dcl}{\mathcal D_{\rm CL}}

\DeclareMathOperator{\arsinh}{arsinh}
\newenvironment{ruledtabular}{\par\centering\begin{adjustbox}{max width=\textwidth}}{\end{adjustbox}\par}

\title{Symmetries of non-local magic in the XY spin chain}

\author*{a}{Sreemayee Aditya}{asreemay@uni-koeln.de}{0000-0002-0412-7944}
\author{a,c}{Xhek Turkeshi}{}{0000-0003-1093-3771}
\author{b}{Pasquale Calabrese}{}{0000-0002-5716-129X}
\author{b,d}{Filiberto Ares}{}{0000-0001-5062-2332}

\affiliation{a}{Institut f\"ur Theoretische Physik, Universit\"at zu K\"oln, Z\"ulpicher Stra\ss e 77a, 50937 K\"oln, Germany}
\affiliation{b}{SISSA and INFN, Via Bonomea 265, 34136 Trieste, Italy}
\affiliation{c}{Institute of Quantum Control, Peter Gr\"unberg Institut (PGI-8), Forschungszentrum J\"ulich GmbH, 52425 J\"ulich, Germany}
\affiliation{d}{Departamento de F\'{\i}sica Te\'orica and CAPA, Universidad de Zaragoza, Pedro Cerbuna 12, 50009 Zaragoza, Spain}

\abstract{%
Entanglement and magic are complementary quantum resources whose interplay can be characterized through non-local magic,  the magic that cannot be removed by any local change of basis. 
Here we investigate the ground state of the XY spin chain using two measures of non-local magic: the min-relative entropy based on stabilizer fidelity and the stabilizer Rényi entropy restricted to local fermionic Gaussian transformations. In the gapped phases, both measures depend asymptotically on the anisotropy and transverse magnetic field only through the Möbius-invariant cross ratio that determines the entanglement spectrum. Consequently, they remain constant along the same curves as the entanglement entropies. We derive analytical expressions for both measures and investigate their behavior under the dualities of the XY chain. While the Gaussian-restricted measure varies smoothly within each gapped region, the fidelity-based measure exhibits nonanalyticities associated with changes in the optimal number of Bell pairs. Along the Ising and XX critical lines, the Gaussian-restricted non-local magic grows logarithmically with subsystem length, with a universal contribution from each gapless point, whereas the fidelity-based measure exhibits double-logarithmic growth with the same leading coefficient on both critical lines. At criticality, Möbius transformations no longer preserve these measures but act asymptotically as an effective rescaling of the subsystem length, allowing us to determine their dependence on the couplings.

}

\begin{document}

\section{Introduction}
\label{sec:intro}

Entanglement~\cite{amico2008,Horodecki2009,Laflorencie_2016} and magic~\cite{Veitch2014,HowardCampbell2017,Leone2022,LeoneBittel2024,HaugPiroli2023} are quantum resources~\cite{ChitambarGour2019} that, beyond their role in quantum information, have become key tools for probing quantum matter. The two resources capture complementary aspects of its phenomenology, behaving markedly differently at criticality~\cite{CalabreseCardy2009,White2021,LeoneIsing2022,Tarabunga2023,HoshinoAshida2026} and out of equilibrium, where they grow, spread, and relax on distinct time scales~\cite{AdityaMpemba2025,AdityaResources2025,AdityaCoherence2026,AdityaEquivalence2026,AdityaFragmented2026}.
An important step towards understanding their interplay is to identify the component of magic that is irreducibly associated with entanglement.
Non-local magic isolates this contribution by quantifying the magic that cannot be removed by local changes of basis on the two sides of a bipartition~\cite{Cao2025,Qian2025}. In other words, it is the minimum of a magic measure over product unitaries acting on each party.

Recent progress has brought scalable measures of non-local magic in terms of the entanglement spectrum~\cite{Sierant2026,Viscardi2026,TorreFranchini2026,FranchiniGiampaolo2026,LiuCui2026,LiuCuiSlightly2026,HuangChenYao2026,SierantSpectral2026,GiampaoloBudget2026,Akella2026,Magni2026,KarjulaMemory2026,JasserFlatland2026}.
These developments have led to connections and applications in holography~\cite{Cao2025}, conformal field theories~\cite{Frau2025}, topological phases~\cite{Korbany2026}, free fermions~\cite{Iannotti2026,Collura2026,Heera2026,JhaFermions2026}, lattice gauge theories~\cite{JhaSU22026}, nuclear systems~\cite{KeebleNuclei2026}, quantum many-body scars~\cite{EbnerScars2026}, many-body localization~\cite{LiLi2026}, and many-body dynamics~\cite{AdityaNLMSpreading2026,KarjulaChaotic2026,ZhangTransport2026,ZhangHydro2026,MinarBarrier2026,ZhangRevivals2026,CaoRebirth2026}.
Non-local magic has also been measured on a superconducting quantum processor~\cite{Ahmad2025}.
Among these scalable quantifiers, the one based on the stabilizer fidelity solves the required minimization over local bases exactly~\cite{Sierant2026,Viscardi2026}. The resulting non-local min-relative entropy of magic $\Dnl$ (which we simply refer to as the non-local magic in the following) measures the distance of the entanglement spectrum of a state from the closest spectrum of Bell pairs~\cite{Sierant2026}. It tightly bounds the non-local stabilizer R\'enyi entropy~\cite{Sierant2026,SierantSpectral2026}, diverges for states that can universally embezzle entanglement~\cite{Sierant2026,vanLuijk2024,KarjulaChaotic2026,ZhangHydro2026}, and, in free-fermion dynamics, saturates at a value that grows logarithmically with the subsystem size, whereas in chaotic dynamics it relaxes to a size-independent value~\cite{AdityaNLMSpreading2026}.

These spectral connections make fermionic Gaussian states a natural setting for studying non-local magic. Gaussian states are fully characterized by their two-point correlations, from which the entanglement spectrum can be computed efficiently, both in equilibrium ~\cite{Peschel2003,PeschelEisler2009,Peschel_2012} and after a quench \cite{CalabreseCardy2005,FagottiCalabrese2008,calabrese2020entanglement}. At the same time, they describe a broad class of free-fermion and spin systems and are generically far from stabilizer states~\cite{ColluraGaussian2026,TurkeshiRandomFGS2026}. 
For fermionic Gaussian states, a complementary approach consists of restricting the optimization to local fermionic Gaussian unitaries~\cite{Iannotti2026,Collura2026}. 
The resulting fermionic Gaussian-restricted (or simply fermionic) non-local magic $\Mfnl$ quantifies the magic that cannot be removed by such local Gaussian operations and can be computed directly from the two-point correlations.

The entanglement spectrum of fermionic Gaussian states exhibits rich geometric structure and subtle symmetries. 
For the gapped ground states of the XY spin chain, the analytic continuation of the two-point correlation functions defines a Riemann surface characterized by four branch points. 
Within each gapped region, the asymptotic entanglement spectrum depends on the Hamiltonian parameters only through a single cross ratio of these points. Certain Möbius transformations preserve this cross ratio and the corresponding entanglement spectrum, thus relating Hamiltonians with different couplings and excitation spectra but identical asymptotic Rényi entanglement entropies~\cite{Ares2016,Ares2017}. 
Since both $\Mfnl$ and $\Dnl$ are determined by the entanglement spectrum, a natural question arises: \textit{how do these geometric symmetries manifest in non-local magic, both in gapped phases and at criticality?}

In this work, we tackle this question by analyzing the ground state of the XY spin chain. In its gapped phases, both $\Mfnl$ and $\Dnl$ depend asymptotically on the anisotropy $\gamma$ and the transverse magnetic field $h$ only through the cross ratio $x=(1-h^2)/\gamma^2$, remaining constant along the same curves as the entanglement entropy~\cite{FIK2007}. We obtain analytical expressions for both quantities and study their behavior under the dualities of the XY chain that preserve the complex structure of the Riemann surface, examining to what extent the known entanglement-entropy relations between dual chains extend to non-local magic.

Along the critical lines, pairs of branch points merge, and, as for the R\'enyi entanglement entropies~\cite{Ares2017}, the M\"obius transformations no longer leave the non-local magic invariant. We determine the asymptotic transformation properties of both measures for large subsystems and use them to obtain their dependence on the couplings along the Ising and XX critical lines. While $\Mfnl$ grows logarithmically with the subsystem length, with a coefficient proportional to the central charge of the corresponding CFT, $\Dnl$ exhibits a double-logarithmic growth with the same coefficient on both critical lines. In both cases, as for the entanglement entropies, the effect of the M\"obius transformations at criticality amounts to an effective rescaling of the subsystem length.

The remainder of the paper is organized as follows. Section~\ref{sec:setup} introduces the model, the measures of non-local magic, and the geometric structure of the entanglement spectrum. Sections~\ref{sec:results} and~\ref{sec:dnlgs} investigate the fermionic Gaussian restricted non-local magic and the non-local magic, respectively, both in the gapped phases and along the critical lines. Finally, Sec.~\ref{sec:discussion} presents our conclusions and discusses possible directions for future work. Technical details of the calculations are deferred to the appendices.

\section{Model, entanglement, and non-local magic}
\label{sec:setup}

\subsection{The XY chain and its Gaussian ground state}
\label{sec:model}

We consider the anisotropic XY spin-$1/2$ chain with a transverse field,
\begin{equation}
H=-\frac12\sum_{n=1}^{N}\left[\frac{1+\gamma}{2}\,\sigma^{x}_{n}\sigma^{x}_{n+1}
+\frac{1-\gamma}{2}\,\sigma^{y}_{n}\sigma^{y}_{n+1}+h\,\sigma^{z}_{n}\right],
\label{eq:H}
\end{equation}
where $\gamma$ is the anisotropy parameter, $h$ is the transverse magnetic field, and $N$ is the number of sites. We consider periodic boundary conditions identifying $N+1$ with 1. 
Without loss of generality, we restrict ourselves to $\gamma,h\ge 0$ (see the reflection of the anisotropy in Sec.~\ref{sec:dualities}). As is well known~\cite{lieb-69}, a Jordan--Wigner transformation maps the Hamiltonian \eqref{eq:H} into a quadratic form in fermionic operators, which is diagonalized in momentum space by a Bogoliubov transformation with angle $\theta_{k}$ given by
\begin{equation}
e^{i\theta_{k}}=\frac{(h-\cos k)+i\gamma\sin k}{\Omega_{k}},\quad 
\Omega_{k}=\sqrt{(h-\cos k)^{2}+\gamma^{2}\sin^{2}k},
\label{eq:bogoliubov}
\end{equation}
where $\Omega_{k}$ is the single-particle dispersion relation. For $\gamma>0$, the model exhibits a ferromagnetic phase for $|h|<1$ and a paramagnetic phase for $|h|>1$, separated by the Ising critical line $|h|=1$, described by a conformal field theory (CFT) with central charge $c=1/2$. Along the XX critical line $\gamma=0$, $|h|<1$, the model is also gapless and described by a CFT with $c=1$. On the circle $\gamma^2+h^2=1$ within the ferromagnetic phase, the two ground states that break the $\mathbb{Z}_2$ spin-parity symmetry are tilted ferromagnetic product states~\cite{Kurmann1982,ms-85}. Throughout this work, we always consider the Bogoliubov vacuum
as the ground state, which preserves the $\mathbb{Z}_2$ spin-flip symmetry.

Since the Hamiltonian is quadratic, its ground state is a fermionic Gaussian state. By Wick's theorem, all higher-order correlation functions can be expressed in terms of two-point functions, which therefore fully characterize the state. If we consider a subsystem $A$ of $\ell$ contiguous sites, then the reduced density matrix $\rho_A$ is itself Gaussian and is thus completely determined by the $2\ell\times 2\ell$ correlation matrix $\GA$ of the Majorana operators restricted to $A$~\cite{Peschel2003,Vidal2003}. This matrix plays the role of the covariance matrix of a classical Gaussian distribution. Due to translation invariance, in the thermodynamic limit $N\to\infty$ at fixed $\ell$, $\GA$ is a block Toeplitz matrix whose entries are the Fourier coefficients of the $2\times2$ symbol $g(k)$,
\begin{equation}
(\GA)_{nm}=\int_{-\pi}^{\pi}\frac{dk}{2\pi}\,e^{ik(n-m)}\,g(k),\qquad
g(k)=\begin{pmatrix} 0 & e^{i\theta_{k}}\\ -e^{-i\theta_{k}} & 0\end{pmatrix}.
\label{eq:symbol}
\end{equation}
The change $h\to-h$ shifts $k\to k+\pi$ and flips the overall sign of the symbol~\eqref{eq:symbol}, leaving the spectrum of $i\GA$ invariant. 
The eigenvalues of $i\GA$ come in pairs $\pm\nu_{l}$, with $\nu_{l}\in[0,1]$. A mode with $\nu_{l}=1$ is unentangled, whereas $\nu_{l}=0$ corresponds to a maximally entangled mode. Equivalently, following Ref.~\cite{Peschel2003}, the reduced density matrix $\rho_A$ can be expressed as a Gibbs state at unit temperature of a quadratic fermionic operator $H_E$, known as the entanglement Hamiltonian, 
\begin{equation}
\rho_{A}=\frac{e^{-H_{E}}}{Z},\qquad
H_{E}=\sum_{l}\epsilon_{l}\,d^{\dagger}_{l}d_{l},\qquad
\nu_{l}=\tanh\frac{\epsilon_{l}}{2},
\label{eq:entH}
\end{equation}
where $d_{l}$ ($d_l^\dagger$) annihilates (creates) the $l$-th entanglement mode and $Z$ is a normalization constant. The single-particle entanglement energies $\epsilon_{l}$, or equivalently the spectrum of $i\GA$, completely determine the spectrum of $\rho_A$ and therefore all the quantities of interest in the following, from the non-local magic and its Gaussian-restricted counterpart to the entanglement entropies.

\subsection{Quantities of interest: non-local magic and entanglement}
\label{sec:linstat}

For a pure state $|\Psi\rangle$ of $N$ qubits, any measure of magic (or non-stabilizerness) $\mathcal{M}(|\Psi\rangle)$ quantifies the resource beyond Clifford operations required for universal quantum computation, vanishing if and only if $|\Psi\rangle$ is a stabilizer state, i.e., a state obtained from a computational basis state by Clifford unitaries. Across a bipartition $A|B$, $\mathcal{M}(|\Psi\rangle)$ contains a local contribution, which can be modified independently in each part, and an irreducible contribution associated with the correlations across the cut. The \emph{non-local magic} isolates the latter by minimizing over local unitaries, possibly supplemented by permutations that preserve the bipartition~\cite{Cao2025,Iannotti2026},
\begin{equation}
\mathcal{M}^{\rm NL}=\min_{U_{A},\,U_{B}}\;
\mathcal{M}\big[(U_{A}\otimes U_{B})\,|\Psi\rangle\big],
\label{eq:NLMabs}
\end{equation}
where $U_{A}$ and $U_{B}$ act on $A$ and on its complement $B$, respectively.

Two concrete choices of $\mathcal{M}$ will be relevant in this work. The first is the stabilizer R\'enyi entropy (SRE) of integer order $\alpha\ge 2$~\cite{Leone2022},
\begin{equation}
M_{\alpha}(|\Psi\rangle)=\frac{1}{1-\alpha}\,\ln\zeta_{\alpha},
\qquad
\zeta_{\alpha}=\frac{1}{2^{N}}\sum_{P\in\mathcal P_{N}}\langle\Psi|P|\Psi\rangle^{2\alpha},
\label{eq:SRE}
\end{equation}
where the sum runs over the $4^{N}$ Pauli strings $\mathcal P_{N}=\{\mathbb{I},X,Y,Z\}^{\otimes N}$. 
The SRE is a magic monotone~\cite{LeoneBittel2024,HaugPiroli2023}, i.e., it does not increase under stabilizer operations, and it has the practical advantage of being expressed through expectation values of Pauli strings. Plugging Eq.~\eqref{eq:SRE} into Eq.~\eqref{eq:NLMabs} gives the non-local SRE,
\begin{equation}
M_{\alpha}^{\rm NL}=\min_{U_{A},\,U_{B}}\;
M_{\alpha}\big[(U_{A}\otimes U_{B})\,|\Psi\rangle\big].
\label{eq:NLM}
\end{equation}
The second choice is based on the stabilizer fidelity, i.e., the largest squared overlap of the state with a stabilizer state~\cite{Sierant2026,Viscardi2026,AdityaNLMSpreading2026}, which defines the non-local min-relative entropy of magic
\begin{equation}
\Dnl=\min_{U_{A},\,U_{B}}\Big\{-\ln\max_{|s\rangle\in{\rm STAB}}\big|\langle s|(U_{A}\otimes U_{B})|\Psi\rangle\big|^{2}\Big\},
\label{eq:DNLdef}
\end{equation}
where ${\rm STAB}$ denotes the set of pure stabilizer states. Although the minimization in Eq.~\eqref{eq:NLM} is intractable in general, $\Dnl$ and $M_{2}^{\rm NL}$ satisfy the universal bounds~\cite{Sierant2026}
\begin{equation}
\max\!\left\{\frac{\Dnl}{C_{\star}},\,\ln\!\frac{2}{1+e^{-\Dnl}}\right\}\le M_{2}^{\rm NL}\le 4\,\Dnl,
\label{eq:DNLbound}
\end{equation}
where $C_{\star}>1$ is a system-size-independent constant. 
Thus, $M_{2}^{\rm NL}$ and $\Dnl$ vanish simultaneously and agree up to constant multiplicative factors, making them effectively equivalent for many-body scaling, while the local-unitary optimization in Eq.~\eqref{eq:DNLdef} was solved exactly in Ref.~\cite{Sierant2026}.
In the following, we therefore refer to $\Dnl$ simply as the \emph{non-local magic}.
Across any bipartition, a stabilizer state is equivalent under local unitaries to a collection of $k$ Bell pairs, whose entanglement spectrum is flat on $2^{k}$ Schmidt values. The optimization therefore reduces to a competition among the dyadic ranks $2^{k}$, and for each rank the optimum is attained by the $2^{k}$ largest Schmidt vectors of $|\Psi\rangle$.
Ordering the Schmidt probabilities of $|\Psi\rangle$ as $p_{1}\ge p_{2}\ge\cdots$ (padded with zeros up to $2^{\min(\ell,N-\ell)}$), one finds
\begin{equation}
\Dnl=-\ln\max_{k}F_{2^{k}},
\qquad
F_{r}=\frac1r\Big(\sum_{j=1}^{r}\sqrt{p_{j}}\Big)^{2},
\label{eq:DNLexact}
\end{equation}
where the maximum runs over $0\le k\le\min(\ell,N-\ell)$.
Here $F_{r}$ is the largest fidelity of $|\Psi\rangle$ with a maximally entangled state of Schmidt rank $r=2^{k}$, i.e., with $k$ Bell pairs. Thus $\Dnl$ is the distance of the entanglement spectrum of $|\Psi\rangle$ from the closest spectrum of Bell pairs~\cite{Sierant2026}. It vanishes whenever the Schmidt spectrum is flat with rank $2^k$, as in product states and collections of Bell pairs. It thus probes the distribution of Schmidt weights among the dyadic ranks rather than the amount of entanglement itself. 
Moreover, $D_{\mathrm{NL}}$ diverges along a family of states if and only if the family can universally embezzle entanglement under local operations and classical communication. For any fixed bipartite pure target state, such a protocol can produce the target and return the catalyst with arbitrarily small joint error~\cite{Sierant2026,vanLuijk2024}.

For a fermionic Gaussian state, a complementary route restricts the minimization of the SRE in Eq.~\eqref{eq:NLM} to local Gaussian unitaries, which defines the \emph{fermionic Gaussian-restricted} (or simply \emph{fermionic}) \emph{non-local magic}~\cite{Iannotti2026},
\begin{equation}
\begin{split}
M_{\alpha}^{\textrm{FNL}}=\min_{U_{O_{A}},\,U_{O_{B}}}\;
M_{\alpha}\big[(U_{O_{A}}\otimes U_{O_{B}})\,|\Psi\rangle\big], \quad
 O_{A}\in O(2\ell),\, O_{B}\in O\big(2(N-\ell)\big),
\end{split}
\label{eq:FNL}
\end{equation}
where $U_{O}$ is the fermionic Gaussian (matchgate) unitary implementing the orthogonal transformation $O$ on the Majorana operators, thereby mapping Gaussian states to Gaussian states. Including the $\det O=-1$ component alongside parity-even Gaussian unitaries ($\det O=+1$) does not affect the minimum, as the two differ by a Pauli operator, under which the SRE is invariant.
By construction, since the local unitaries entering the definition of $M_\alpha^{{\rm FNL}}$ form a subset of those in the definition of $M_\alpha^{{\rm NL}}$, we have $M_{\alpha}^{\textrm{NL}}\le M_{\alpha}^{\textrm{FNL}}$. 
For $\alpha=2$, Ref.~\cite{Iannotti2026} proved that the minimum in Eq.~\eqref{eq:FNL} is attained in the Botero--Reznik canonical form~\cite{BoteroReznik2004}, the Gaussian analogue of the Schmidt decomposition, in which the state factorizes into pairs of correlated modes shared across the cut, each characterized by a single $\nu_{l}$, together with unentangled local modes. Evaluating the SRE on this form yields
\begin{equation}
\MfnlA{\alpha}=\sum_{l=1}^{\ell}\mm_{\alpha}(\nu_{l}^{2}),\quad \mm_{\alpha}(\varrho)=\frac{1}{1-\alpha}\ln\!\left[\frac{(1-\varrho)^{\alpha}+1+\varrho^{\alpha}}{2}\right],
\label{eq:FNLdef}
\end{equation}
which gives the minimum for $\alpha=2$ and is conjectured to do so also for integer $\alpha>2$, with supporting numerical evidence~\cite{Iannotti2026}.
In the following, we focus on the case $\alpha=2$; since the eigenvalues of $i\GA$ occur in pairs $\pm\nu_{l}$ and the one-mode weight is even, Eq.~\eqref{eq:FNLdef} can be written as
\begin{equation}
\Mfnl=\frac12\Tr\, w(i\GA),
\label{eq:weight}
\end{equation}
where the one-mode weight takes the simple form
\begin{equation}
w(\nu)\equiv\mm_{2}(\nu^{2})=-\ln\!\big(1-\nu^{2}+\nu^{4}\big).
\label{eq:weightw}
\end{equation}
Observe that the weight vanishes at both endpoints, $w(0)=w(1)=0$: neither an unentangled mode nor a maximally entangled one carries fermionic non-local magic. Therefore, entanglement is necessary but not sufficient for non-local magic~\cite{Iannotti2026}.

Thus $\Mfnl$ is an additive function of the entanglement modes determined solely by the correlation matrix $i\GA$, just as the entanglement entropies. Indeed, since $\rho_A$ in Eq.~\eqref{eq:entH} factorizes over the entanglement modes, any additive quantity takes the form $\sum_l f(\nu_l)=\tfrac12\Tr f(i\GA)$ whenever $f$ is even. In particular, the R\'enyi entanglement entropy
\begin{equation}
S_\alpha=\frac{1}{1-\alpha}\ln\tr(\rho_A^\alpha)
\end{equation}
reads
\begin{equation}
S_{\alpha}=\sum_{l}s_{\alpha}(\nu_{l}),~~
s_{\alpha}(\nu)=\frac{1}{1-\alpha}\ln\!\left[\Big(\tfrac{1+\nu}{2}\Big)^{\!\alpha}+\Big(\tfrac{1-\nu}{2}\Big)^{\!\alpha}\right].
\label{eq:Sweight}
\end{equation}
Hence, the entanglement entropy and the fermionic non-local magic only differ in the one-mode weight applied to the same spectrum. Throughout, we use natural logarithms, so that both the entanglement entropies and the non-local magic are measured in nats.

For a Gaussian state, the Schmidt probabilities entering Eq.~\eqref{eq:DNLexact} are the products~\cite{Peschel2003,CalabreseLefevre2008}
\begin{equation}
p_{\boldsymbol\sigma}=\prod_{l=1}^{\ell}\frac{1+\sigma_{l}\nu_{l}}{2},
\qquad\sigma_{l}=\pm1,
\label{eq:schmidtprod}
\end{equation}
where $\sigma_{l}$ labels the two states, occupied or empty, of the $l$-th entanglement mode. Hence $\Dnl$ is also determined by the spectrum $\{\nu_{l}\}$ of the correlation matrix $i\GA$. Unlike $S_{\alpha}$ and $\Mfnl$, however, $\Dnl$ is not additive, as it depends on the ordering of these products. Nevertheless, it can be characterized in terms of sums over the entanglement modes through the distribution $P(E)=\sum_{i}p_{i}\,\delta(E-E_{i})$ of the many-body entanglement energy $E_{i}=-\ln p_{i}$. When $P$ is smooth on the scale of $\ln2$, the maximum in Eq.~\eqref{eq:DNLexact} selects its peak, and $\Dnl\simeq-\ln(4P_{\max})$, where $P_{\max}$ is the height of the peak~\cite{AdityaNLMSpreading2026}.

For critical ground states, conformal field theory fixes the leading scaling of the moments of the reduced density matrix up to non-universal $n$-dependent prefactors~\cite{CalabreseCardy2004,CalabreseCardy2009}. Neglecting this residual $n$-dependence yields the conformal form $\Tr\rho_{A}^{n}\simeq e^{-b(n-1/n)}$~\cite{CalabreseLefevre2008}, which also holds approximately near criticality, where the single-particle entanglement energies become dense. Away from the critical lines, this approximation is no longer valid, as the Schmidt values in the gapped phases form the geometric sequence of Eq.~\eqref{eq:FIKTspec} and $\Dnl$ is evaluated directly from it (see Sec.~\ref{sec:dnlclosed}). Within this approximation, all R\'enyi moments, and hence the entire Schmidt spectrum, are determined by a single parameter $b$, given by the R\'enyi-$\infty$ entropy
\begin{equation}
b=S_{\infty}=-\ln p_{1}=\sum_{l}\ln\frac{2}{1+\nu_{l}} .
\label{eq:bdef}
\end{equation}
Here $p_{1}$ is the largest Schmidt probability. The number of Schmidt values larger than or equal to $\lambda$ is then described by the continuous counting function $n(\lambda)=I_{0}\big(2\sqrt{b\ln(p_{1}/\lambda)}\big)$, where $I_{0}$ is the modified Bessel function of the first kind of order zero~\cite{CalabreseLefevre2008}. The sums $\sum_{j\le r}\sqrt{p_{j}}$ of the $r$ largest Schmidt amplitudes entering Eq.~\eqref{eq:DNLexact} can therefore be evaluated in closed form (see Appendix~\ref{app:DNLCL}), yielding
\begin{equation}
\begin{gathered}
\Dnl\simeq\Dcl(b)\equiv-\ln\max_{k}\left\lbrace\frac{e^{-b}}{2^{k}}\Big[2^{k}e^{-s_{k}/2}+e^{2b}\big(1-Q_{1}(2\sqrt b,\sqrt{s_{k}})\big)\Big]^{2}\right\rbrace,
\end{gathered}
\label{eq:DCL}
\end{equation}
where $Q_{1}$ is the Marcum $Q$-function, a standard special function given by the tail probability of a Rician (non-central chi) distribution, whose integral representation we recall in Appendix~\ref{app:DNLCL}, and $s_{k}=\ln(p_{1}/\lambda_{k})$ is the logarithmic gap between $p_{1}$ and the $2^{k}$-th largest Schmidt value $\lambda_{k}$. For given $b$ and $k$, $s_k$ is implicitly determined by the condition $n(\lambda_k)=I_{0}\big(2\sqrt{bs_{k}}\big)=2^{k}$.
In the limit $b\to\infty$, which on the critical lines corresponds to $\ell\to\infty$, one has (see Appendix~\ref{app:DNLCL})
\begin{equation}\label{eq:DCLasym_main}
\Dcl(b)\simeq\frac12\ln(\pi b/4).
\end{equation}

\subsection{Contour representation and the elliptic curve}
\label{sec:curve}

To determine the entanglement spectrum in the large-$\ell$ limit, we follow Refs.~\cite{ItsJinKorepin2005,ItsMezzadriMo2008,Ares2016}. Let us introduce the characteristic polynomial $D_A(\lambda)=\det(\lambda\mathbb{I}-i\GA)$, whose zeros are the eigenvalues $\pm\nu_l$ of $i\Gamma_A$. For any function $f$ analytic in a neighborhood of $[-1,1]$, Cauchy's residue theorem gives
\begin{equation}
\Tr f(i\GA)=\frac{1}{2\pi i}\oint_{\mathcal C}d\lambda\,f(\lambda)\,
\frac{d}{d\lambda}\ln D_{A}(\lambda),
\label{eq:contour}
\end{equation}
where the contour $\mathcal C$ surrounds the interval $[-1,1]$, which contains all the eigenvalues $\pm \nu_l$. For fermionic non-local magic, this contour representation applies directly with $f(\lambda)=w(\lambda)$, which has branch points outside the contour $\mathcal{C}$. For the R\'enyi entropies, the same representation applies with $f(\lambda)=s_\alpha(\lambda)$ after the usual prescription that displaces the branch points of $s_{\alpha}$ at $\lambda=\pm1$ slightly outside the contour $\mathcal{C}$.

The asymptotic behaviour of $\ln D_{A}$ for large $\ell$ is governed by the analytic continuation of the symbol $g(k)$ of the matrix $\Gamma_A$ to the complex plane. Setting $z=e^{ik}$, the phase $e^{2i\theta_{k}}$ extends to a rational function of $z$, whose zeros and poles are the branch points of $e^{i\theta_{k}}$. These are given by the four roots of the polynomial $P(z)$ that defines the hyperelliptic curve
\begin{equation}
\eta^{2}=P(z)\equiv\big[(1+\gamma)z^{2}-2hz+(1-\gamma)\big]\big[(1-\gamma)z^{2}-2hz+(1+\gamma)\big],
\label{eq:curve}
\end{equation}
The four branch points on the Riemann sphere are $z_\pm$ and $z_\pm^{-1}$ (with $z_-=0$ and $z_-^{-1}=\infty$ at $\gamma=1$), where
\begin{equation}
z_{\pm}=\frac{h\pm\sqrt{h^{2}+\gamma^{2}-1}}{1+\gamma}.
\label{eq:zpm}
\end{equation}
For distinct branch points, the curve~\eqref{eq:curve} defines a compact Riemann surface of genus one, i.e., a torus, obtained by gluing two copies of the Riemann sphere along cuts that join pairs of branch points.
On this surface $e^{i\theta_{k}}$ becomes single valued, which is why this torus geometry controls the spectrum of $i\GA$. In particular, the asymptotic analysis of the block Toeplitz determinant, which reduces to a Wiener--Hopf factorization problem solved with Riemann--Hilbert techniques \cite{ItsMezzadriMo2008,Widom1974}, gives
\begin{equation}
\ln D_{A}(\lambda)=\ell\,\ln(\lambda^{2}-1)+\ln\!\big[\hat\vartheta\big(\beta(\lambda)\big)\,\hat\vartheta\big(-\beta(\lambda)\big)\big]+\cdots,
\label{eq:logD}
\end{equation}
where
\begin{equation}
\beta(\lambda)=\frac{1}{2\pi i}\ln\frac{\lambda+1}{\lambda-1},
\end{equation}
and $\hat\vartheta$ is a normalized theta function on the torus,
\begin{equation}
\vartheta\thch{\mu}{\nu}(s|\tau)=\sum_{n\in\mathbb Z}e^{i\pi\tau(n+\mu)^{2}+2\pi i(s+\nu)(n+\mu)},\qquad
\hat\vartheta(s)=\frac{\vartheta\thch{\mu}{\nu}(s|\tau)}{\vartheta\thch{\mu}{\nu}(0|\tau)}.
\label{eq:thetachar}
\end{equation}
Here $\tau$ is the modulus of the torus, while the half-integer characteristics $(\mu,\nu)$ depend on the arrangement of the branch points. 
Both are specified below. 
The ellipsis in Eq.~\eqref{eq:logD} stands for subleading corrections that vanish in the limit $\ell\to\infty$. Importantly, Eq.~\eqref{eq:logD} is independent of the choice of $f$, providing a common starting point for the entanglement entropies and fermionic non-local magic.

The key geometric property is that a M\"obius transformation, i.e., a fractional linear map of the Riemann sphere, 
\begin{equation}
z\ \longmapsto\ z'=\frac{az+b}{cz+d},
\qquad
\begin{pmatrix}a&b\\ c&d\end{pmatrix}\in SL(2,\mathbb C),
\label{eq:mobius}
\end{equation}
moves the four branch points while preserving the complex structure of the associated torus. This structure is determined by the cross ratio $x$ of the branch points~\eqref{eq:zpm} of the hyperelliptic curve~\eqref{eq:curve}. Following Ref.~\cite{Ares2016}, we define this cross-ratio as 
\begin{equation}
x=\frac{(z_{+}-z_{+}^{-1})(z_{-}-z_{-}^{-1})}
{(z_{+}-z_{-}^{-1})(z_{-}-z_{+}^{-1})}
=\frac{1-h^{2}}{\gamma^{2}}.
\label{eq:crossratio}
\end{equation}
Thus, varying the couplings $(\gamma,h)$ while keeping $x$ fixed changes the positions of the branch points without altering the conformal structure of the associated torus. As we show below, this invariance translates into an invariance of the entanglement spectrum and, consequently, of the non-local magic measures in the gapped regime.

\subsection{The three gapped regions: moduli and single-particle entanglement energies}
\label{sec:regions}

Following Ref.~\cite{Ares2016}, we distinguish three gapped regions in the $(h, \gamma)$-phase diagram according to the value of $x$ in Eq.~\eqref{eq:crossratio} and the position of the branch points with respect to the unit circle. In region 1a, $0<x<1$ ($\gamma^{2}+h^{2}>1$, $|h|<1$), the roots $z_{\pm}$ are real and lie inside the unit circle. In region 1b, $x>1$ ($\gamma^{2}+h^{2}<1$), they form a complex-conjugate pair inside the unit circle. Finally, in region 2, $x<0$ ($h>1$ in our convention), $z_{-}$ lies inside and $z_{+}$ outside the unit circle, so the two interior branch points are $z_{-}$ and $z_{+}^{-1}$. In regions 1a and 1b, the normalized theta function in Eq.~\eqref{eq:logD} is $\vartheta_2$, corresponding to characteristics $(\mu,\nu)=(-1/2,0)$, whereas in region 2 it is $\vartheta_3$, with $(\mu,\nu)=(0,0)$.

To make the dependence on the cross-ratio $x$ in Eq.~\eqref{eq:logD} explicit, it is convenient to parametrize the modulus $\tau$ in terms of the elliptic modulus $\xi$ through
\begin{equation}
\tau=i\frac{\K(\xi')}{\K(\xi)},\qquad \xi'=\sqrt{1-\xi^2},
\end{equation}
where $\K$ denotes the complete elliptic integral of the first kind. Since the complex structure of the torus is determined by the cross ratio $x$, the elliptic modulus $\xi$ can also be expressed in terms of $x$. The precise relation depends on the arrangement of the branch points and takes the following form in the three gapped regions:
\begin{equation}
\xi^{2}=
\displaystyle\begin{cases}
1-x=\frac{h^{2}+\gamma^{2}-1}{\gamma^{2}}, & \text{region 1a},\\
1-\frac1x=\frac{1-h^{2}-\gamma^{2}}{1-h^{2}}, & \text{region 1b},\\
\frac{1}{1-x}=\frac{\gamma^{2}}{h^{2}+\gamma^{2}-1}, & \text{region 2}.
\end{cases}
\label{eq:ximoduli}
\end{equation}
At criticality, the closing of the energy gap is accompanied by the merging of pairs of branch points on the unit circle, causing the torus to pinch, i.e., a non-contractible cycle shrinks to a point. There is one pinching on the Ising line and two on the XX line. In both cases, the surface degenerates as $\xi\to1$ and the modular parameter $\tau$ tends to zero. On the circle $h^2+\gamma^2=1$ with $\gamma>0$, pairs of branch points coincide and the curve degenerates, even though the chain remains gapped.

In the large-$\ell$ limit, the asymptotic expression for the characteristic polynomial in Eq.~\eqref{eq:logD} relates the eigenvalues of $i\GA$ to the zeros of the theta functions~\cite{ItsJinKorepin2005}.
The zeros of $\hat\vartheta(\beta)$ are located at
\begin{equation}
\beta_{n,m}=\left(n+\frac12-\nu\right)
+\left(m+\frac12-\mu\right)\tau,\qquad n,m\in\mathbb Z.
\end{equation}
Given that $\nu_{l}=\tanh(\epsilon_{l}/2)$, the regular spacing of these zeros in the complex $\beta$-plane translates into equally spaced single-particle entanglement energies $\epsilon_l$. The characteristic $\mu$ determines whether these energies occur at even or odd multiples of a common scale $\varepsilon$, distinguishing the ordered and disordered phases:
\begin{equation}
\epsilon_{l}=
\begin{cases}
2l\,\varepsilon, & l=0,1,2,\ldots\quad\text{(regions 1a, 1b)},\\[2pt]
(2l+1)\,\varepsilon, & l=0,1,2,\ldots\quad\text{(region 2)},
\end{cases}
\label{eq:ladders}
\end{equation}
where
\begin{equation}
\varepsilon=\pi\,\frac{\K(\xi')}{\K(\xi)},
\label{eq:ladder}
\end{equation}
with the modulus $\xi$ of each region in Eq.~\eqref{eq:ximoduli}. Equation~\eqref{eq:ladders} can also be derived using the corner-transfer-matrix solution of the model~\cite{CalabreseCardy2004,Peschel2004,PeschelEisler2009,Calabrese_2010,alba2012}.  In the large-$\ell$ limit, the degeneracy of the non-zero single-particle entanglement-energy levels $\epsilon_l$ depends on the number of boundaries between subsystem $A$ and its complement. For an interval in the bulk, which has two endpoints, each level is therefore doubly degenerate. In the ordered phase, the zero mode $\epsilon_{0}=0$ is an exception, occurring only once.  This zero mode, which is maximally entangled, contributes $\ln2$ to the entropy but does not contribute to the magic, since $w(0)=0$. The entanglement spectrum in the gapped regime is thus entirely determined by the elliptic modulus $\xi$ and the theta characteristics, both fixed by the configuration of the branch points of the hyperelliptic curve.

\section{Fermionic Gaussian-restricted non-local magic}
\label{sec:results}

We now investigate the consequences of the geometric structure of the entanglement spectrum for fermionic non-local magic $\Mfnl$. In the gapped phases, we examine its invariance under physically admissible M\"obius transformations, derive closed-form expressions in the three regions of the phase diagram, and study how the known dualities of the XY chain extend to non-local magic. We then turn to the critical lines, where $\Mfnl$ grows logarithmically with the subsystem length and is no longer invariant under M\"obius transformations.

\subsection{M\"obius symmetry of fermionic non-local magic}
\label{sec:hidden}

As discussed in Secs.~\ref{sec:curve} and \ref{sec:regions}, within each gapped region the single-particle entanglement energies~\eqref{eq:ladders} depend on the coupling constants $(\gamma,h)$ only through the cross ratio $x$ of the four branch points of the hyperelliptic curve~\eqref{eq:curve}. Since fermionic non-local magic is additive over the entanglement modes, it follows that
\begin{equation}
\MfnlA{\alpha}(\gamma,h)\simeq\mathfrak M_{\alpha}(x),
\label{eq:hidden}
\end{equation}
for every order $\alpha$ for which Eq.~\eqref{eq:FNLdef} holds, as the single-particle entanglement energies~\eqref{eq:ladders} are independent of $\alpha$.

Equation~\eqref{eq:hidden} identifies curves in the $(h,\gamma)$-plane along which fermionic non-local magic remains unchanged. To understand how this invariance can be realized through transformations of the couplings $(h, \gamma)$, we return to the M\"obius transformations~\eqref{eq:mobius} of the branch points of the Riemann surface defined by the hyperelliptic curve~\eqref{eq:curve}. Although all such transformations preserve the cross ratio $x$, only a subset maps the branch points of the XY chain to those corresponding to another set of physical couplings $(h',\gamma')$. We now identify these transformations and determine their action on $(h,\gamma)$. For a Hamiltonian with real couplings, the branch points of the associated hyperelliptic curve occur in pairs related by complex conjugation and inversion $z\to1/z$. A M\"obius transformation must preserve these relations for the transformed branch points to correspond to another physically admissible Hamiltonian. Up to field reversal $z\mapsto -z$ ($h\to -h$), these constraints restrict the physically admissible transformations to the inversion $z'=1/z$ and a continuous family forming the Lorentz group $SO(1,1)$~\cite{Ares2016},
\begin{equation}
z\ \longmapsto\ \frac{z\cosh\zeta+\sinh\zeta}{z\sinh\zeta+\cosh\zeta},
\qquad \zeta\in\mathbb{R}.
\label{eq:boost}
\end{equation}
Under this transformation, the branch points $z_\pm$ in Eq.~\eqref{eq:zpm} are mapped to those of an XY chain with couplings~\cite{Ares2016}
\begin{equation}
\gamma'=\frac{\gamma}{h\sinh2\zeta+\cosh2\zeta},
\qquad
h'=\frac{h\cosh2\zeta+\sinh2\zeta}{h\sinh2\zeta+\cosh2\zeta}.
\label{eq:flow}
\end{equation}
In other words, the Lorentz boost~\eqref{eq:boost} is a one-parameter change of the coupling constants that drags the branch points along the flow lines of $SO(1,1)$ while keeping the cross ratio fixed. This transformation has two fixed points, $z=\pm1$.
These correspond to the points at which the four branch points coalesce when the couplings approach $(h,\gamma)=(\pm1,0)$, namely the intersections of the Ising and XX critical lines.

Observe that the transformation in Eq.~\eqref{eq:boost} is \emph{not} a symmetry of the Hamiltonian: under it, the dispersion relation behaves as a homogeneous field of scaling dimension one \cite{Ares2016}, i.e., it is multiplied by the Jacobian of the change of momentum raised to that dimension, as a primary field in conformal field theory,
\begin{equation}
\begin{split}
|N(\zeta)|\,\Omega'(k')&=\frac{\partial k'}{\partial k}\,\Omega(k),
\qquad
e^{ik'}=\frac{e^{ik}\cosh\zeta+\sinh\zeta}{e^{ik}\sinh\zeta+\cosh\zeta},
\end{split}
\label{eq:homog}
\end{equation}
where $N(\zeta)=h\sinh2\zeta+\cosh2\zeta$ restores the normalization used in Eq.~\eqref{eq:flow}.
Thus, within the gapped phases, while the single-particle dispersion relation is reparametrized and rescaled under the Lorentz transformations~\eqref{eq:boost}, the spectrum of the ground-state two-point correlation matrix and, consequently, all its spectral functionals, including the entanglement spectrum, remain invariant in the limit $\ell\to\infty$.

\begin{figure}[t]
\centering
\includegraphics[width=0.85\columnwidth]{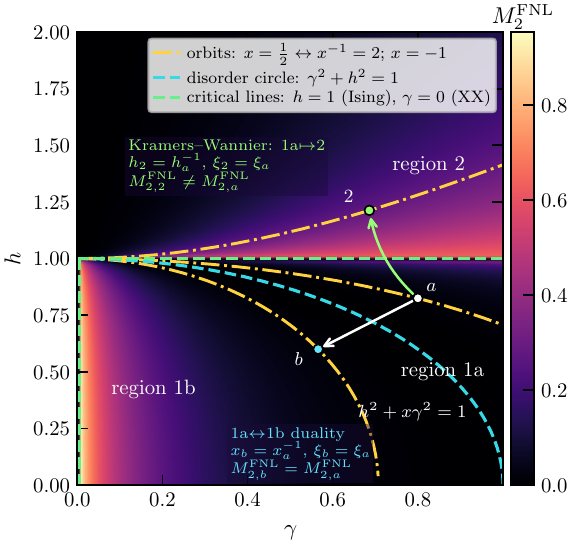}
\caption{Ground-state fermionic non-local magic $\Mfnl$ in the $(\gamma,h)$ plane in the limit $\ell\to\infty$. The yellow dash-dotted curves are the conics~\eqref{eq:conics} with $x=1/2$ and $x=2$, related by the duality $x\to x^{-1}$, and with $x=-1$, the image of $x=1/2$ under the Kramers--Wannier duality~\eqref{eq:KW}. Each conic~\eqref{eq:conics} is an $SO(1,1)$ orbit and hence a curve of both constant entanglement entropy and constant $\Mfnl$. The cyan dashed curve is the circle $\gamma^2+h^2=1$, on which $\Mfnl$ vanishes, and the green dashed lines are the Ising ($h=1$) and XX ($\gamma=0$, $|h|<1$) critical lines. The arrows illustrate the duality between the chain $a$ in region 1a and the chain $b$ in region 1b~\eqref{eq:dualIb}, which preserves $\Mfnl$, and the Kramers--Wannier duality~\eqref{eq:KW} between $a$ and the chain $2$ in region 2, which preserves the modulus of the torus but shifts the single-particle entanglement energies by half a spacing and thus changes $\Mfnl$.}
\label{fig:phase}
\end{figure}

In summary, the Lorentz boost~\eqref{eq:boost} moves $(\gamma,h)$ along a curve of constant $x$. Hence, the $SO(1,1)$ orbits are the conics
\begin{equation}
h^2+x\gamma^2=1,
\label{eq:conics}
\end{equation}
along which the fermionic non-local magic is constant. These conics coincide with the curves of constant entanglement entropy found in Ref.~\cite{FIK2007} for any R\'enyi index $\alpha$. Figure~\ref{fig:phase} displays three representative orbits. Together with the inversion $z\to1/z$, analyzed in Sec.~\ref{sec:dualities}, the Lorentz transformations~\eqref{eq:boost} exhaust the admissible M\"obius transformations~\eqref{eq:mobius} and constitute the common symmetry group of the ground-state entanglement entropy and fermionic non-local magic.

\subsection{Closed-form expressions in the gapped regions}
\label{sec:gapped}

We now use the single-particle entanglement energies~\eqref{eq:ladders} to obtain a closed-form expression for fermionic non-local magic. As discussed in Sec.~\ref{sec:regions}, in the limit $\ell\to\infty$, the nonzero single-particle entanglement energies are doubly degenerate due to the two boundaries of subsystem $A$. Since fermionic non-local magic is additive over the entanglement modes, this twofold degeneracy gives an overall factor of $2$~\cite{Iannotti2026},
\begin{equation}
\Mfnl=
\begin{dcases}
2\sum_{l=1}^{\infty}\mm_{2}\!\big(\tanh^{2}l\varepsilon\big), & \text{regions 1a, 1b},\\
2\sum_{l=0}^{\infty}\mm_{2}\!\Big(\tanh^{2}\tfrac{(2l+1)\varepsilon}{2}\Big), & \text{region 2},
\end{dcases}
\label{eq:laddersum}
\end{equation}
Both sums converge exponentially fast and can be resummed exactly. Let us write $\nu=\tanh\varphi$ and $t=e^{-2\varphi}$; then the argument of the logarithm in the magic weight $w(\nu)$, Eq.~\eqref{eq:weightw}, factorizes as
\begin{equation}
1-\nu^{2}+\nu^{4}=\frac{t^{4}+14\,t^{2}+1}{(1+t)^{4}}
=\frac{(t^{2}+e^{2iz_{*}})(t^{2}+e^{-2iz_{*}})}{(1+t)^{4}}
\label{eq:factorization}
\end{equation}
where $z_{*}=i\arccosh 2$ is fixed by the roots $\nu^{2}=e^{\pm i\pi/3}$ of the weight. Evaluating $t$ at the single-particle entanglement energies $\epsilon_l$, we have $t_l=e^{-\epsilon_l}$. Using Eq.~\eqref{eq:ladder}, this gives $t_l=q^{2l}$ in regions 1a and 1b and $t_l=q^{2l+1}$ in region 2, where $q=e^{-\varepsilon}$ is the nome of the torus, the natural expansion parameter of its theta functions. The products over $l$ then reduce to Jacobi theta functions and $q$-Pochhammer symbols $(a;q)_{\infty}=\prod_{n\ge0}(1-aq^{n})$ (Appendix~\ref{app:theta}), yielding
\begin{equation}
\Mfnl=
\begin{dcases}
\mathcal T_{2}\big(1-x\big), & \text{region 1a},\\[2pt]
\mathcal T_{2}\Big(1-\frac1x\Big), & \text{region 1b},\\[2pt]
\mathcal T_{3}\Big(\frac{1}{1-x}\Big), & \text{region 2},
\end{dcases}\ 
\label{eq:regional}
\end{equation}
where the arguments are the values of the squared elliptic modulus $\xi^2$ in the three regions, given in Eq.~\eqref{eq:ximoduli}. Writing the standard Jacobi theta functions as $\vartheta_{\sigma}(z,q)$ with angular argument $z=\pi s$ and nome $q=e^{i\pi\tau}$ relative to Eq.~\eqref{eq:thetachar}, the functions $\mathcal T_\sigma$ are defined by
\begin{equation}
\begin{split}
\mathcal T_{\sigma}\big(\xi^{2}\big)&=2\,
\ln\!\left[\frac{\vartheta_{\sigma}(0,q)^{2}\,\big(q^{4};q^{4}\big)_{\infty}}
{\big(q^{2};q^{2}\big)_{\infty}^{2}\,\vartheta_{\sigma}\!\big(i\arccosh 2,\;q^{2}\big)}\right],
\end{split}
\label{eq:thetaclosed}
\end{equation}
with $q=e^{-\pi\K(\xi')/\K(\xi)}$. These expressions are the analogues of the corresponding expressions for the entanglement entropies obtained in Ref.~\cite{ItsJinKorepin2005}. Although their functional forms differ, both quantities depend on the coupling constants through the same elliptic modulus. The change from $\vartheta_2$ to $\vartheta_3$ between the ferromagnetic and paramagnetic phases reflects the shift in the single-particle entanglement energies in Eq.~\eqref{eq:ladders}.

\subsection{Dualities}
\label{sec:dualities}

Besides the continuous Lorentz symmetry, there are also discrete transformations that relate the different gapped regions. Following Ref.~\cite{Ares2016}, we call duality a mapping between the couplings $(h,\gamma)$ of two XY chains in different regions that preserves the modulus of the associated Riemann surface. There are two such dualities. While the first preserves the entanglement spectrum, the second relates chains with different entanglement entropies, whose sum can be expressed in terms of a third XY chain through an addition rule~\cite{Ares2016}. Before examining these dualities, we consider the simpler transformation $\gamma\mapsto-\gamma$.

\paragraph{Reflection of the anisotropy.}
Since the cross ratio $x=(1-h^2)/\gamma^2$ is invariant under $\gamma\to-\gamma$, we have
\begin{equation}
\MfnlA{\alpha}(-\gamma,h)=\MfnlA{\alpha}(\gamma,h).
\label{eq:duality}
\end{equation}
On the hyperelliptic curve~\eqref{eq:curve}, the transformation $\gamma\to-\gamma$ exchanges the two quadratic factors in Eq.~\eqref{eq:curve}, leaving the curve unchanged. The corresponding branch points are exchanged under the inversion $z\to1/z$, one of the admissible M\"obius transformations. In the spin chain, this mapping is implemented by an on-site rotation of $\pi/2$ about the $z$-axis, under which $\sigma^x\to\sigma^y$ and $\sigma^y\to-\sigma^x$. In fermionic language, this rotation corresponds to a local Gaussian unitary. Therefore, unlike the continuous Lorentz transformations, the reflection of the anisotropy leaves the fermionic non-local magic invariant for any subsystem length $\ell$, both in the gapped phases and at criticality.

\paragraph{Duality between regions 1a and 1b.}
In region 1, Eq.~\eqref{eq:regional} is invariant under $x\to x^{-1}$. As in Ref.~\cite{Ares2016}, this invariance follows from exchanging the two roots inside the unit circle while keeping their inverses fixed. On the torus, this permutation is a Dehn twist~\cite{AlvarezGaume1986}, i.e., the operation of cutting the surface along a non-contractible cycle, rotating one of the borders by a full turn, and gluing them again; together with a second twist, it generates the modular group. Since the resulting pairs of roots are no longer related by inversion, a subsequent M\"obius transformation is needed to bring them back to the form required by an XY chain, which yields a chain in region 1b with~\cite{Ares2016}
\begin{equation}
\gamma_{b}=\sqrt{1-h_{a}^{2}},
\qquad
h_{b}=\sqrt{1-\gamma_{a}^{2}}.
\label{eq:dualIb}
\end{equation}
 This map requires $\gamma_{a}\le1$; for $\gamma_{a}>1$, one first must move along the orbit~\eqref{eq:conics} with a Lorentz boost. Here $x_{b}=x_{a}^{-1}$ and $\xi_{b}^{2}=1-1/x_{b}=1-x_{a}=\xi_{a}^{2}$. Since the two chains also share the characteristics $\mu=-1/2$ of the theta function in Eq.~\eqref{eq:logD}, the entanglement spectra of the two subsystems coincide in the limit $\ell\to\infty$ and, hence,
\begin{equation}
\MfnlA{\alpha}(\gamma_{b},h_{b})\simeq\MfnlA{\alpha}(\gamma_{a},h_{a}),
\label{eq:dualIbM}
\end{equation}
for every $\alpha$, although the spectrum of the XY Hamiltonian changes.

\paragraph{Duality between regions 1a and 2: Kramers--Wannier duality.}
The second duality of Ref.~\cite{Ares2016} exchanges one real root with its inverse, $z_{a+}\to z_{a+}^{-1}$, and keeps the other two roots fixed. It maps region 1a onto region 2, with
\begin{equation}
h_{2}=\frac{1}{h_{a}},
\qquad
\frac{\gamma_{2}^{2}-1}{h_{2}}=\frac{\gamma_{a}^{2}-1}{h_{a}}.
\label{eq:KW}
\end{equation}
For $\gamma_{a}=1$, the second relation gives $\gamma_{2}=1$, and Eq.~\eqref{eq:KW} reduces to $h_{2}=1/h_{a}$. This is the Kramers--Wannier duality of the transverse-field Ising chain \cite{KramersWannier1941}, which maps the ordered phase, $h<1$, onto the disordered one, $h>1$, and whose self-dual point is the critical point $h=1$. Equation~\eqref{eq:KW} extends it to the XY chain \cite{Ares2016}. Under this map, the dispersion relation is only rescaled,
\begin{equation}
\Omega_{2}(k)=\frac{1}{h_{a}}\,\Omega_{a}(k),
\end{equation}
so that the spectrum of the Hamiltonian is preserved up to an overall factor. Since the duality exchanges a branch point with its inverse while leaving the set of four branch points unchanged, the Riemann surface does not change, and neither does its modulus,
\begin{equation}
\xi_{2}^{2}=\frac{\gamma_{2}^{2}}{h_{2}^{2}+\gamma_{2}^{2}-1}
=\frac{h_{a}^{2}+\gamma_{a}^{2}-1}{\gamma_{a}^{2}}=\xi_{a}^{2}.
\label{eq:KWmodulus}
\end{equation}
What changes under the duality is the assignment of the branch points as zeros or poles of the rational function obtained by analytically continuing $e^{2i\theta_k}$ to the complex plane, as discussed in Sec.~\ref{sec:curve}. This exchange leaves the modulus of the torus unchanged but modifies the theta characteristic $\mu$ in Eq.~\eqref{eq:logD}, from $\mu=-1/2$ in region 1a to $\mu=0$ in region 2. The single-particle entanglement energies are fixed by the zeros of this theta function, and the change of $\mu$ shifts them by half a spacing: the energies $0,2\varepsilon,4\varepsilon,\ldots$ of region 1a become $\varepsilon,3\varepsilon,5\varepsilon,\ldots$ in region 2. Therefore, the two dual chains share the modulus $\tau$ and, consequently, the parameter $\varepsilon$, but not the spectrum of the two-point correlation matrix, so that their entanglement entropies \cite{Ares2016} and their non-local magic take different values.

Thus, the two dualities~\eqref{eq:dualIb} and~\eqref{eq:KW} act differently on the spectra: the duality between regions 1a and 1b preserves the spectrum of the two-point correlation matrix while changing that of the Hamiltonian, whereas the Kramers--Wannier duality rescales the Bogoliubov dispersion and changes the asymptotic spectrum of the two-point correlation matrix.
Consequently, both the entanglement entropy and non-local magic are invariant under the first duality, but generally change under the second.

\paragraph{Addition rule: the two Kramers--Wannier duals and region 1b.}
Although the Kramers--Wannier duality does not preserve the magic, the two dual theories combine into a chain in region 1b \cite{Ares2016}. This follows from the identity of theta functions with characteristics
\begin{equation}
\hat\vartheta\thch{1/2}{0}(s|\tau)\,\hat\vartheta\thch{0}{0}(s|\tau)=\hat\vartheta\thch{1/2}{0}(s|\tau/2),
\label{eq:thetaLanden}
\end{equation}
whose left-hand side contains the characteristics of region 1a, $\mu=-1/2$ (equivalent to $1/2$), and of region 2, $\mu=0$. The right-hand side is the theta function of a chain $T$ in region 1b with modulus $\tau_{T}=\tau/2$, obtained by the ascending Landen transformation $\xi\to2\sqrt{\xi}/(1+\xi)$. One may choose \cite{Ares2016}
\begin{equation}
h_{T}=\sqrt{1-\gamma_{a}^{2}},
\qquad
\gamma_{T}=\gamma_{a}\,\frac{1-\sqrt{1-x_{a}}}{1+\sqrt{1-x_{a}}}.
\label{eq:Tcouplings}
\end{equation}
As in Eq.~\eqref{eq:dualIb}, this choice requires $\gamma_{a}\le1$. Hence, in the large-$\ell$ limit, the characteristic polynomial of $T$ for $2\ell$ sites factorizes into the characteristic polynomials of the two dual chains for $\ell$ sites each: their single-particle entanglement energies, $0,2\varepsilon,4\varepsilon,\ldots$ and $\varepsilon,3\varepsilon,\ldots$, combine into $0,\varepsilon,2\varepsilon,\ldots$, and $\rho^{T}_{A}$ is asymptotically isospectral to $\rho^{a}_{A}\otimes\rho^{2}_{A}$. As for the R\'enyi entropies \cite{Ares2016}, the magic is therefore additive,
\begin{equation}
M_{2}^{\textrm{FNL},\,a}+M_{2}^{\textrm{FNL},\,2}\simeq M_{2}^{\textrm{FNL},\,T}.
\label{eq:addition}
\end{equation}
For the Ising chain, $\gamma_{a}=1$, Eq.~\eqref{eq:Tcouplings} gives the XY chain without field, $h_{T}=0$ and $\gamma_{T}=(1-h_{a})/(1+h_{a})$, which is equivalent to two decoupled Ising chains with fields $h_{a}$ and $1/h_{a}$, i.e. to an Ising chain and its Kramers--Wannier dual \cite{IgloiJuhasz2008}. In this case, Eq.~\eqref{eq:addition} holds exactly for any $\ell$, provided the subsystem length in the chain $T$ is twice that in the two Ising chains, while for $\gamma_{a}\neq1$ it holds asymptotically as $\ell\to\infty$.

\subsection{Critical lines: logarithmic scaling and M\"obius transformations}
\label{sec:critical}

As discussed in Sec.~\ref{sec:regions}, at criticality pairs of branch points merge on the unit circle, causing the torus to pinch. In this limit, $\xi\to1$ and $\varepsilon\to0$, so that the single-particle entanglement energies become dense and the sums in Eq.~\eqref{eq:laddersum} diverge. At the same time, the merging of the branch points gives rise to jump discontinuities in the symbol $g(k)$ of the correlation matrix. The asymptotic expression for $\ln D_A(\lambda)$ in Eq.~\eqref{eq:logD} is therefore no longer valid. These jump discontinuities give rise to additional terms proportional to $\ln\ell$, which can be studied using the Fisher--Hartwig formula~\cite{FisherHartwig1968, JinKorepin2004, DeiftItsKrasovsky2013} and its generalizations to block Toeplitz determinants~\cite{Ares2015, aefq-18}.

Following Refs.~\cite{FisherHartwig1968,DeiftItsKrasovsky2013,Ares2017}, let $R$ be the number of pinchings of the Riemann surface. Each pinching occurs at a point $u_\kappa=e^{ik_\kappa}$ on the unit circle, where $k_\kappa$ is a momentum at which the dispersion relation vanishes and the symbol $g(k)$ is discontinuous.  Along the Ising and XX critical lines, the dispersion is linear around these momenta, and the low-energy physics is described by conformal field theory. Denoting the set of these pinching points $u_\kappa$ by $\underline u$, the Fisher--Hartwig expansion gives (see Appendix~\ref{app:beta})
\begin{equation}
\Mfnl(\underline{u})=\bfnl R\ln\ell+R\Bfnl+\Phi(\underline u;h,\gamma)+\cdots,
\label{eq:scaling}
\end{equation}
where $\bfnl$ and $\Bfnl$ are constants independent of the positions of the pinchings and the  couplings $(h, \gamma)$. They replace the corresponding coefficients in the entanglement-entropy expansion.  

We first focus on the logarithmic growth of non-local magic at criticality. Each pinching contributes $\bfnl$ to the coefficient of $\ln\ell$, in analogy with the contribution $(\alpha+1)/(12\alpha)$ to the R\'enyi entropy. Using Eq.~\eqref{eq:factorization}  and the inversion identity of the dilogarithm, we obtain
\begin{eqnarray}
\bfnl&=&\frac{2}{\pi^{2}}\int_{0}^{\infty}w(\tanh\varphi)\,d\varphi\nonumber\\
&=&\frac{\pi^{2}-\ln^{2}\!\big(7-4\sqrt3\big)}{4\pi^{2}}
=0.07427\ldots\;.
\label{eq:betaclosed}
\end{eqnarray}
For the critical Ising chain, Eq.~\eqref{eq:betaclosed} reproduces the closed form derived in Ref.~\cite{Iannotti2026}. Here the same coefficient is obtained for each pinching on both the Ising and XX critical lines.

The second coefficient, $\Bfnl$, can be expressed as an integral involving the $\Gamma$ function, following the analogous calculation for the entanglement entropy in Ref.~\cite{Ares2014},
\begin{equation}
\begin{split}
\Bfnl&=-\frac1\pi\int_{-1}^{1}w'(\lambda)\,
\operatorname{Im}\ln\Gamma\!\Big(\tfrac12+i\,\omega(\lambda)\Big)\,d\lambda
=0.0908350,\\
\omega(\lambda)&=\frac{1}{2\pi}\ln\frac{1-\lambda}{1+\lambda}.
\end{split}
\label{eq:Bfnl}
\end{equation}
If the von Neumann weight is used instead, the same expression yields the known constant of the entropy, $I_{1}=0.2475090$~\cite{JinKorepin2004,Calabrese_2010b,Ares2017}. No elementary form is known for $\Bfnl$.

\paragraph{Breaking of M\"obius invariance.} We now turn to the third term $\Phi(\underline{u};h,\gamma)$ in Eq.~\eqref{eq:scaling}, which contains the dependence on the couplings $(h,\gamma)$. To understand this dependence, we examine the effect of Lorentz transformations on non-local magic at criticality. In contrast to the gapped phases, non-local magic is no longer invariant under these transformations along the critical lines. Although they preserve the number of pinchings and hence leave the first two terms in Eq.~\eqref{eq:scaling} unchanged, they modify the third term $\Phi(\underline{u};h,\gamma)$. Following Ref.~\cite{Ares2017} and under the matching assumption~\eqref{eq:assumptionC} (see Appendix~\ref{app:anomaly}), we obtain the transformation law for $\Phi(\underline{u};h,\gamma)$,
\begin{equation}
\ \
\Mfnl{}'(\underline u')=\Mfnl(\underline u)
+\bfnl\sum_{\kappa=1}^{R}\ln\bigg|\frac{\partial u'_{\kappa}}{\partial u_{\kappa}}\bigg|+\cdots\,. \ \ 
\label{eq:anomaly}
\end{equation}
As in the case of the R\'enyi entanglement entropy~\cite{Ares2017},
this transformation law coincides with that of the logarithm
of a product of homogeneous fields inserted at the pinching
points, with weight $\bfnl$ instead of $(\alpha+1)/(12\alpha)$.

On the XX line, $\gamma=0$, $|h|<1$, particle-number conservation allows us to express $D_A(\lambda)$ in terms of scalar Toeplitz determinants, for which the standard Fisher--Hartwig formula applies~\cite{JinKorepin2004,Calabrese_2010b}. This formula gives the coupling-dependent contribution $\Phi(\underline{u}; h, \gamma)$ explicitly in terms of the positions of the pinchings,
\begin{equation}
\Phi(h,0)=-\bfnl \sum_{1\leq\kappa\ne\nu\leq R}
(-1)^{\kappa+\nu}\ln|u_\kappa-u_\nu|.
\end{equation}
There are two pinchings at the Fermi points $u_{1,2}=e^{\pm ik_F}$, with $\cos k_F=h$, and hence
\begin{equation}
\Mfnl\big|_{\gamma=0}=2\bfnl\ln\ell+\bfnl\ln\big[4(1-h^2)\big]+2\Bfnl+\cdots.
\label{eq:XXline}
\end{equation}
This expression requires  $\ell\sin k_F=\ell\sqrt{1-h^2}\gg1$.

On the Ising line, $h=1$, $\gamma>0$, the presence of pairing terms in the Hamiltonian breaks particle-number conservation and prevents the reduction of $D_A(\lambda)$ to a scalar Toeplitz determinant. Consequently, the standard Fisher--Hartwig formula cannot be applied directly to determine $\Phi(1,\gamma)$. Instead, we resort to the transformation law~\eqref{eq:anomaly} and the addition rule~\eqref{eq:addition} to determine it. 
Along this critical line, there is a single pinching at $u=1$, whose position is independent of the anisotropy. Nevertheless, $\Phi(1,\gamma)$ varies with $\gamma$, as follows from the transformation law \eqref{eq:anomaly}. The Lorentz transformation~\eqref{eq:boost} gives $\gamma'=e^{-2\zeta}\gamma$ and $\partial u'/\partial u|_{u=1}=e^{-2\zeta}$, so that Eq.~\eqref{eq:anomaly} transports the value at $\gamma'$ along the whole line,
\begin{equation}\label{eq:Phi_transf_ising}
\Phi(1,\gamma')-\Phi(1,\gamma)
=\bfnl\ln\frac{\gamma'}{\gamma}.
\end{equation}
To determine $\Phi(1,\gamma)$, it is therefore sufficient to know its value at a single point along the Ising line. We choose the point $\gamma=1$, where we can exploit the exact identity established in Eq.~\eqref{eq:addition} between the non-local magic at $(h,\gamma)=(1,1)$ and $(0,0)$,
\begin{equation}
\Mfnl(1,1;\ell)=\frac{1}{2}\Mfnl(0,0;2\ell).
\end{equation}
Combining this identity with the asymptotic expansion \eqref{eq:XXline} at $h=0$, we obtain $\Phi(1,1)=\bfnl\ln 4$. Therefore, inserting this result in Eqs.~\eqref{eq:Phi_transf_ising} and~\eqref{eq:scaling}, we find  
\begin{equation}
\Mfnl\big|_{h=1}=\bfnl\ln\big(4\gamma\,\ell\big)+\Bfnl+\cdots.
\label{eq:Isingline}
\end{equation}
This expression requires $\gamma\ell\gg1$.

\begin{figure*}[t]
\centering
\includegraphics[width=0.99\textwidth]{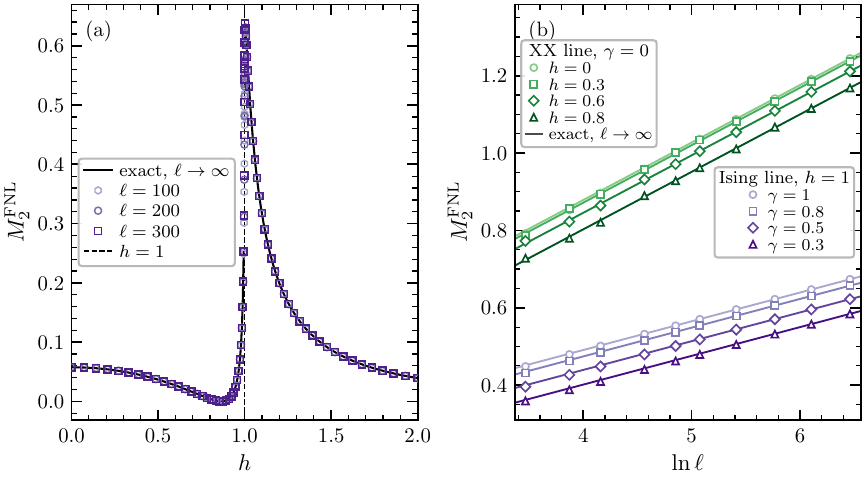}%
\caption{Fermionic non-local magic $\Mfnl$ in the ground state of the XY chain. (a) $\Mfnl$ as a function of $h$ for $\gamma=0.5$. The solid black curve is the analytical result~\eqref{eq:regional}--\eqref{eq:thetaclosed} for $\ell\to\infty$, while the symbols are the exact numerical results obtained from the two-point correlation matrix for $\ell=100$, $200$, and $300$. The vertical dashed line marks the Ising critical point $h=1$. (b) $\Mfnl$ as a function of $\ln\ell$ on the Ising critical line ($h=1$) for different values of $\gamma$ and on the XX critical line ($\gamma=0$) for different values of $h$. The symbols are the numerical results, and the solid lines are the asymptotic expressions~\eqref{eq:Isingline} and~\eqref{eq:XXline}, respectively.}
\label{fig:gs-checks}
\end{figure*}

In Fig.~\ref{fig:gs-checks}, we test the ground-state formulas and their finite-size behavior at criticality. Away from $h=1$, the numerical results obtained from the two-point correlation matrix converge rapidly with $\ell$ to the closed form in the thermodynamic limit. 
On the Ising and XX critical lines, the numerical results exhibit the logarithmic growth predicted by Eqs.~\eqref{eq:Isingline} and \eqref{eq:XXline}, 
respectively,  with slopes corresponding to one and two pinchings and offsets in agreement with the analytical coupling-dependent expressions.
The agreement with the numerical results also provides support for the matching assumption underlying the Möbius transformation law \eqref{eq:anomaly}.

\section{Non-local magic}
\label{sec:dnlgs}

We now extend the previous analysis to the non-local magic $\Dnl$. Unlike the R\'enyi entanglement entropy $S_\alpha$ and the fermionic non-local magic $\Mfnl$, $\Dnl$ is not additive over the entanglement modes, and its evaluation requires ordering the Schmidt probabilities and determining the optimal dyadic rank. We first examine how the Lorentz transformations~\eqref{eq:boost} act on the Schmidt probabilities and their degeneracies, establishing the invariance of $\Dnl$ in the gapped regime. We then derive analytical expressions for $\Dnl$ in the three gapped regions (Sec.~\ref{sec:dnlclosed}), investigate to what extent the relations between dual chains established in the previous section carry over to $\Dnl$ (Sec.~\ref{sec:dnldual}), and finally examine its scaling and transformation properties along the critical lines (Sec.~\ref{sec:dnlcrit}).

\paragraph{Structure of the Schmidt spectrum.} For a subsystem of $\ell\to\infty$ contiguous sites, the complete spectrum of the reduced density matrix $\rho_{A}$ was obtained in Ref.~\cite{FIKT2011}. In our notation, the distinct Schmidt values form a geometric sequence in the nome $q=e^{-\varepsilon}$ of Sec.~\ref{sec:gapped},
\begin{equation}
\lambda_{n}=
\begin{cases}
p_{1}\,q^{2n}, & \text{regions 1a, 1b},\\
p_{1}\,q^{n}, & \text{region 2},
\end{cases}
\qquad n=0,1,2,\ldots,
\label{eq:FIKTspec}
\end{equation}
where $p_{1}=\lambda_{0}$ is the largest Schmidt value. Each value $\lambda_{n}$ appears $g_{n}$ times, with
\begin{equation}
g_{n}=
\begin{cases}
2b_{n}=2,4,6,12,18,\ldots, & \text{regions 1a, 1b},\\
a_{n}=1,2,1,2,4,\ldots, & \text{region 2}.
\end{cases}
\label{eq:FIKTdeg}
\end{equation}
Here $b_{n}=\sum_{l=0}^{n}p_{\mathcal N}(l)\,p_{\mathcal N}(n-l)$ and $a_{n}=\sum_{l=0}^{n}p_{\mathcal O}(l)\,p_{\mathcal O}(n-l)$, where $p_{\mathcal N}(l)$ and $p_{\mathcal O}(l)$ are the number of partitions of $l$ into distinct parts and into distinct odd parts, respectively \cite{FIKT2011}. The expressions for $a_n$ and $b_n$ follow from the possible occupations of the single-particle entanglement levels in Eq.~\eqref{eq:ladders}, taking into account the double degeneracy of the nonzero levels. In the ferromagnetic regions, the zero mode $\epsilon_0=0$ introduces an additional factor of two in the degeneracy of each Schmidt value~\cite{Peschel2004,MurcianoDiGiulioCalabrese2020}. Thus, within each gapped region, the degeneracies $g_n$ are independent of the coupling constants $(\gamma, h)$.

\paragraph{M\"obius invariance and constant-$\Dnl$ lines.} Within each gapped region, in the limit $\ell\to\infty$, the largest Schmidt probability $p_1$ and the nome $q=e^{-\varepsilon}$ depend on the coupling constants $(\gamma,h)$ only through the cross ratio $x$, while the degeneracies $g_n$ are independent of them. Therefore, the entire ordered Schmidt spectrum is determined by $x$, and hence
\begin{equation}
\Dnl(\gamma,h)\simeq\mathfrak{D}_{\sigma}(x).
\end{equation}
Here, as in Eq.~\eqref{eq:regional}, $\sigma=2$ in regions 1a and 1b and $\sigma=3$ in region 2. The Lorentz transformations~\eqref{eq:boost} thus leave $\Dnl$ asymptotically invariant, and the conics~\eqref{eq:conics} are also curves of constant $\Dnl$.  For finite subsystems, the invariance is only approximate, with finite-size corrections becoming more pronounced as the critical lines are approached. As we will see below, the boundaries between regions of the parameter space with different optimal dyadic ranks are themselves conics of this family.

\begin{figure*}[t]
\centering
\begin{minipage}[t]{0.52\textwidth}
\centering
\includegraphics[width=\linewidth]{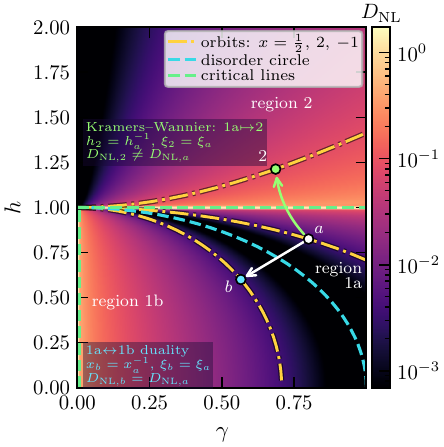}\\[1pt]
{\small (a)}
\end{minipage}\hfill
\begin{minipage}[t]{0.46\textwidth}
\centering
\includegraphics[width=\linewidth]{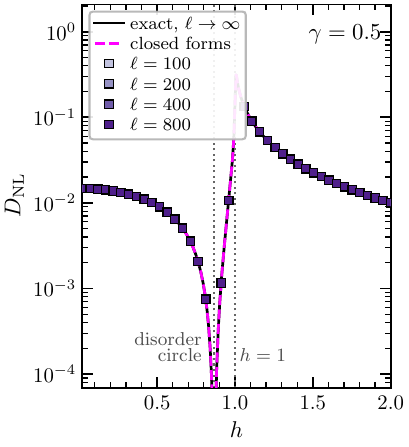}\\[2pt]
{\small (b)}
\end{minipage}
\caption{Ground-state non-local magic $\Dnl$ in the XY chain. (a) $\Dnl$ in the $(\gamma,h)$ plane in the limit $\ell\to\infty$. The yellow dash-dotted curves are the conics~\eqref{eq:conics} with $x=1/2$, $x=2$, and $x=-1$, along which $\Dnl$ is constant. The cyan dashed curve is the circle $\gamma^2+h^2=1$, on which $\Dnl$ vanishes, and the green dashed lines are the Ising ($h=1$) and XX ($\gamma=0$, $|h|<1$) critical lines. The arrows illustrate the duality~\eqref{eq:dualIb} between the chain $a$ in region 1a and the chain $b$ in region 1b, which preserves $\Dnl$, and the Kramers--Wannier duality~\eqref{eq:KW} between $a$ and the chain $2$ in region 2, which changes $\Dnl$. (b) $\Dnl$ as a function of $h$ for $\gamma=0.5$. The solid black curve is the exact result for $\ell\to\infty$, the dashed magenta curves are the closed-form expressions~\eqref{eq:Dreg1} and~\eqref{eq:Dreg2}. The symbols are the exact numerical results obtained from the two-point correlation matrix for $\ell=100$, $200$, $400$, and $800$. The vertical dotted lines mark the intersection with the circle $\gamma^2+h^2=1$ and the Ising critical point $h=1$.}
\label{fig:dnl-gs}
\end{figure*}

\subsection{Closed forms of $\Dnl$ in every region}
\label{sec:dnlclosed}

\paragraph{Factorization.} By Eq.~\eqref{eq:FIKTspec}, every Schmidt value is $p_{1}$ times an integer power of $q$, and every amplitude $\sqrt{p_{j}}$ is $\sqrt{p_{1}}$ times a power of $q^{1/2}$. As in Ref.~\cite{Sierant2026}, we call $r=2^{k}$ a dyadic rank. The fidelity $F_{r}$ in Eq.~\eqref{eq:DNLexact} is determined by the partial sum of the $r$ largest Schmidt coefficients \cite{Sierant2026}. For each dyadic rank, $F_{r}$ then factorizes as $F_{r}=p_{1}\,\bar A_{r}^{2}/r$, where $\bar A_{r}$ is the sum of the $r$ largest amplitudes in units of $\sqrt{p_{1}}$. Maximizing over $r=1,2,4,\ldots$, we obtain
\begin{equation}
\Dnl=S_{\infty}-\ln\mathcal G_{\sigma}(\varepsilon),\qquad
\mathcal G_{\sigma}(\varepsilon)=\max_{r=2^{k}}\frac{\bar A_{r}^{2}}{r}\ \ge1,
\label{eq:Dsplit}
\end{equation}
which is exact for $\ell\to\infty$. The first term is the min-entropy, $-\ln F_{1}$ with $F_{1}=p_{1}$, which is the contribution of the sector $k=0$. According to Refs.~\cite{FIK2008,FIKT2011}, it reads
\begin{equation}
S_{\infty}=\frac13\ln2+
\begin{dcases}
\frac{\varepsilon}{6}+\frac13\ln\xi-\frac16\ln\xi', & \text{regions 1a, 1b},\\[2pt]
-\frac{\varepsilon}{12}-\frac16\ln(\xi\xi'), & \text{region 2},
\end{dcases}
\label{eq:SinfFIK}
\end{equation}
where $\xi$ and $\xi'=\sqrt{1-\xi^{2}}$ are the regional moduli of Eq.~\eqref{eq:ximoduli}.
The second term in Eq.~\eqref{eq:Dsplit} contains the ratio $\mathcal G_{\sigma}=F_{r^{*}}/F_{1}$, where $r^{*}=2^{k_{\star}}$ and $k_{\star}$ labels the optimal Bell-pair sector, i.e. the maximizing $k$~\cite{Sierant2026}. It therefore accounts for the reduction of non-local magic relative to the min-entropy when the optimal Schmidt rank is larger than one. The ratio $\mathcal G_{\sigma}$ depends only on $\varepsilon$ and on the degeneracies~\eqref{eq:FIKTdeg}; the labels $\sigma=2$ (regions 1a, 1b) and $\sigma=3$ (region 2) follow Eq.~\eqref{eq:regional}.

\paragraph{Regions 1a and 1b.} Let us take $y=e^{-\varepsilon}$, so that $\lambda_{n}=p_{1}y^{2n}$ and $\sqrt{\lambda_{n}}=\sqrt{p_{1}}\,y^{n}$. According to Eq.~\eqref{eq:FIKTdeg}, the ordered spectrum begins with two values $p_{1}$, four values $p_{1}y^{2}$, and six values $p_{1}y^{4}$. Summing the square roots of the $r=1,2,4,8$ largest values, we find
\begin{equation}
\begin{gathered}
\frac{F_{1}}{p_{1}}=1,\qquad\frac{F_{2}}{p_{1}}=\frac{(1+1)^{2}}{2}=2,\\
\frac{F_{4}}{p_{1}}=\frac{(2+2y)^{2}}{4}=(1+y)^{2},\qquad\frac{F_{8}}{p_{1}}=\frac{(2+4y+2y^{2})^{2}}{8}=\frac{(1+y)^{4}}{2}.
\end{gathered}
\label{eq:F1ab}
\end{equation}
Three conclusions follow. First, $F_{2}=2F_{1}$ for every $\varepsilon$, since the zero mode makes the two largest Schmidt values equal, $p_{2}=p_{1}$; hence $k_{\star}\ge1$. Second, $F_{4}=\sqrt{F_{2}F_{8}}$ is the geometric mean of $F_2$ and $F_8$ and therefore cannot exceed both of them. As a result, the optimal rank jumps directly from $k_{\star}=1$ to $k_{\star}=3$. This is a consequence of the twofold degeneracy of the nonzero single-particle entanglement levels associated with the two boundaries of the subsystem. Third, $F_{8}>F_{2}$ if and only if $(1+y)^{2}>2$, i.e., $y>\sqrt2-1$, or $\varepsilon<-\ln(\sqrt2-1)=\arsinh1$. We thus obtain
\begin{equation}
\Dnl=
\begin{dcases}
S_{\infty}-\ln2, & \varepsilon\ge\arsinh1,\\[2pt]
S_{\infty}+\ln2-4\ln(1+y), & \varepsilon_{2}^{(\mathrm{ord})}\leq\varepsilon<\arsinh1.
\end{dcases}
\label{eq:Dreg1}
\end{equation}
Deep in the ordered phase, $k_{\star}=1$ and $\Dnl$ is the min-entropy minus $\ln2$.
As $\varepsilon$ decreases below $\arsinh1$, $k_{\star}=3$ becomes optimal and remains so down to the next threshold $\varepsilon_{2}^{(\mathrm{ord})}\approx 0.562$ (Table~\ref{tab:dnlsector}).

\paragraph{Circle $\gamma^2+h^2=1$.} On this circle (with $\gamma>0$), which separates regions 1a and 1b, we have $x=1$ and, hence, $\xi=0$ and $\varepsilon=\infty$. All the non-zero single-particle entanglement energies diverge and only the zero mode survives. The Schmidt spectrum is then, for $\ell\to\infty$, $\{\tfrac12,\tfrac12\}$, a flat spectrum of dyadic rank $2$ \cite{Kurmann1982,Ares2016}. Therefore, $S_{\alpha}=S_{\infty}=\ln2$ for every $\alpha$, $\Mfnl=0$, and $F_{2}=1$, so that
\begin{equation}
\Dnl\big|_{\gamma^{2}+h^{2}=1}=0 .
\label{eq:Ddisorder}
\end{equation}
On this circle, the Bogoliubov vacuum is a cat state formed by a superposition of two tilted ferromagnetic product states. The flat Schmidt spectrum implies that, in the limit $\ell\to\infty$, this state is equivalent to a stabilizer state under local unitaries with respect to the bipartition. Close to the circle, $q\simeq\xi^2/16$ and $S_\infty-\ln 2\simeq2q^2$. Equation~\eqref{eq:Dreg1} therefore gives $\Dnl\simeq\xi^4/128$. Since $\xi^2=1-x$ in region 1a and $\xi^2=1-1/x$ in region 1b, on both sides of the circle we obtain
\begin{equation}
\Dnl\simeq\frac{(x-1)^2}{128},\qquad x\to1.
\end{equation}

\paragraph{Region 2.} In this region, we take $y=e^{-\varepsilon/2}$, so that again $\lambda_{n}=p_{1}y^{2n}$, but now with degeneracies $1,2,1,2,4,\ldots$ and no zero mode. Proceeding as before, we obtain
\begin{equation}
\frac{F_{1}}{p_{1}}=1,\qquad\frac{F_{2}}{p_{1}}=\frac{(1+y)^{2}}{2},\qquad\frac{F_{4}}{p_{1}}=\frac{(1+y)^{4}}{4}.
\label{eq:F2reg}
\end{equation}
In the absence of the zero mode, we have $F_{2}=\sqrt{F_{1}F_{4}}$, so that $F_2$ cannot exceed both $F_1$ and $F_4$. Comparing the latter two, we find that $F_4>F_1$ if and only if $y>\sqrt2-1$. Hence
\begin{equation}
\Dnl=
\begin{dcases}
S_{\infty}, & \varepsilon\ge2\arsinh1,\\[2pt]
S_{\infty}+2\ln2-4\ln(1+y), & \varepsilon_{2}^{(\mathrm{dis})}\le\varepsilon<2\arsinh1.
\end{dcases}
\label{eq:Dreg2}
\end{equation}
Deep in the paramagnetic phase, $k_{\star}=0$ and $\Dnl$ is the min-entropy itself. As $\varepsilon$ decreases below $2\arsinh1$, $k_{\star}=2$ becomes optimal and remains so down to the next threshold $\varepsilon_{2}^{(\mathrm{dis})}=\ln 2$ (Table~\ref{tab:dnlsector}). Equation~\eqref{eq:Dreg2} covers most of the paramagnetic region, except in the vicinity of the critical lines. Notice that in both the ferromagnetic and paramagnetic regions, the first change of $k_{\star}$ occurs at the same amplitude ratio $y=\sqrt2-1$, but the corresponding thresholds in $\varepsilon$ differ by a factor of two because the lowest nonzero single-particle entanglement energy is $2\varepsilon$ in regions 1a and 1b and $\varepsilon$ in region 2. As shown in Fig.~\ref{fig:dnl-gs}(b), Eqs.~\eqref{eq:Dreg1} and \eqref{eq:Dreg2} reproduce the exact $\Dnl$.

\paragraph{Changes of the optimal dyadic rank.} Equations~\eqref{eq:Dreg1} and \eqref{eq:Dreg2} describe the first two sectors of optimal dyadic rank in the ferromagnetic and paramagnetic regions, respectively. As the critical lines are approached ($\varepsilon\to0$), further changes of the optimal rank occur. The resulting piecewise dependence of $\Dnl$ on $\varepsilon$ can be characterized by determining the thresholds $\varepsilon_p$ at which the fidelities of two competing dyadic ranks coincide. Since $\varepsilon$ depends on the couplings only through the cross ratio $x$, the boundaries between sectors with different optimal ranks are given by the conics $h^2+x_p\gamma^2=1$, where $x_p$ is the value of the cross ratio corresponding to $\varepsilon_p$. Although $\Dnl$ remains continuous across these boundaries, its first derivative is discontinuous whenever the derivatives of the competing fidelities differ. These nonanalyticities arise from changes in the optimal dyadic rank rather than from changes in the phase of the ground state, and have no counterpart in the entanglement entropy or the fermionic non-local magic.

The expressions~\eqref{eq:Dreg1} and~\eqref{eq:Dreg2} can be generalized to arbitrary optimal dyadic ranks. To obtain a common expression for the ferromagnetic and paramagnetic regions, we introduce $n_0$, the number of zero modes in the single-particle entanglement spectrum, with $n_0=1$ in regions 1a and 1b and $n_0=0$ in region 2. Let $A_{r^*}(y)$ denote the sum of the $r^*/2^{n_0}$ largest Schmidt amplitudes, in units of $\sqrt{p_1}$, after removing the degeneracy associated with the zero mode. The sum of the $r^*$ largest amplitudes of the complete spectrum is then $2^{n_0}\sqrt{p_1}A_{r^*}(y)$. Substituting this into Eq.~\eqref{eq:Dsplit}, we obtain
\begin{equation}
\Dnl=S_{\infty}-2\ln A_{r^*}(y)+\ln r^*-2n_{0}\ln2.
\label{eq:Dsector}
\end{equation}
For a given dyadic rank $r$, the polynomial $A_r(y)$ is determined by the degeneracies $b_n$ and $a_n$ in the ferromagnetic and paramagnetic regions, respectively. The condition $F_r=F_{r'}$ for two competing ranks reduces to
\begin{equation}
\frac{A_r(y)}{\sqrt{r}}=\frac{A_{r'}(y)}{\sqrt{r'}}.
\label{eq:rankthreshold}
\end{equation}
The thresholds $\varepsilon_p$ between successive sectors are thus determined by polynomial equations in $y$. Table~\ref{tab:dnlsector} lists the corresponding intervals of $\varepsilon$, the optimal dyadic ranks, and the polynomials $A_{r^*}(y)$ entering Eq.~\eqref{eq:Dsector}.

\paragraph{Approach to criticality.} As the critical lines are approached ($\varepsilon\to0$), the single-particle entanglement energies become dense and increasingly large dyadic ranks become optimal. 
In this limit, the leading behavior of the R\'enyi moments of $\rho_A$ coincides with that of the conformal expression discussed in Sec.~\ref{sec:linstat}, with $b=S_\infty\simeq\pi^2/(12\varepsilon)$, as follows from Eq.~\eqref{eq:SinfFIK}. The optimal dyadic rank grows exponentially in $1/\varepsilon$. At the level of the exponent,
\begin{equation}
\ln r^{*}\simeq 2b\simeq\pi^{2}/(6\varepsilon).
\label{eq:kstar}
\end{equation}
In this regime, rather than evaluating $\Dnl$ directly from the ordered Schmidt spectrum, we can follow the asymptotic analysis of Appendix~\ref{app:DNLCL}, where $\Dnl$ is obtained from a Gaussian approximation to the probability distribution of the many-body entanglement energies. As $\varepsilon\to0$, this distribution has the same leading variance as in the conformal case, $C\simeq2b$. Within this approximation, Eq.~\eqref{eq:DCLasym_main} thus also applies when approaching the critical lines from the gapped regions. Using $b\simeq\pi^{2}/(12\varepsilon)$ and $\varepsilon\simeq\pi^{2}/\ln(16/\xi'^{2})$~\cite{DLMF}, we obtain
\begin{equation}
\Dnl\simeq\frac12\ln\Big[\frac{\pi}{48}\ln\frac{16}{\xi'^{2}}\Big],\qquad\xi'\to0,
\label{eq:DNLeps}
\end{equation}
where $\xi'^{2}\simeq|x|$ near the Ising line and $\xi'^{2}\simeq1/x$ near the XX line. Thus, $\Dnl$ exhibits a double-logarithmic divergence as the critical lines are approached.
We stress that this result describes approaching criticality after taking the large-subsystem limit within the gapped phase.

\begin{table}[t]
\caption{Optimal dyadic rank $r^{*}=2^{k_{\star}}$, where $k_{\star}$ labels the optimal Bell-pair sector (in regions 1a and 1b, it includes the zero mode), as a function of $\varepsilon$ and of the cross ratio $x$. The changes in the optimal rank $r^*$ occur along the conics $x=x_p$ listed in the table. For values of $\varepsilon$ smaller than those reported in the table, the optimal rank is asymptotically given by Eq.~\eqref{eq:kstar}, and $\Dnl$ is well approximated by the conformal result $\Dnl\simeq\Dcl(S_\infty)$.}
\label{tab:dnlsector}
\begin{ruledtabular}
\renewcommand{\arraystretch}{1.2}
\begin{tabular}{|c|c|c|c|}
\hline
\multicolumn{4}{|c|}{region 2 ($x<0$)}\\
\hline
$r^{*}$ & $A_{r^{*}}$, $y=e^{-\varepsilon/2}$ & $\varepsilon$ & $|x_p|$\\
\hline
1 & $1$ & $\ge1.763$ & $\ge6.1\times10^{-2}$\\
\hline
4 & $(1+y)^{2}$ & $0.693$--$1.763$ & $1.0\times10^{-5}$--$6.1\times10^{-2}$\\
\hline
8 & $(1+y)^{2}+2y^{3}+2y^{4}$ & $0.594$--$0.693$ & $9.9\times10^{-7}$--$1.0\times10^{-5}$\\
\hline
16 & $(1+y)^{2}+2y^{3}+4y^{4}+4y^{5}+2y^{6}$ & $0.448$--$0.594$ & $4.4\times10^{-9}$--$9.9\times10^{-7}$\\
\hline
32 & $(1+y)^{2}+2y^{3}+4y^{4}+4y^{5}+5y^{6}+6y^{7}+7y^{8}$ & $0.376$--$0.448$ & $6.5\times10^{-11}$--$4.4\times10^{-9}$\\
\hline
\multicolumn{4}{|c|}{regions 1a ($0<x<1$) and 1b ($x>1$)}\\
\hline
$r^{*}$ & $A_{r^{*}}$, $y=e^{-\varepsilon}$ & $\varepsilon$ & $x_p$ (1a) \,/\, $1/x_p$ (1b)\\
\hline
2 & $1$ & $\ge0.881$ & $\ge2.2\times10^{-4}$\\
\hline
8 & $(1+y)^{2}$ & $0.562$--$0.881$ & $3.7\times10^{-7}$--$2.2\times10^{-4}$\\
\hline
16 & $1+2y+3y^{2}+2y^{3}$ & $0.460$--$0.562$ & $7.8\times10^{-9}$--$3.7\times10^{-7}$\\
\hline
32 & $1+2y+3y^{2}+6y^{3}+4y^{4}$ & $0.383$--$0.460$ & $1.0\times10^{-10}$--$7.8\times10^{-9}$\\
\hline
64 & $1+2y+3y^{2}+6y^{3}+9y^{4}+11y^{5}$ & $0.320$--$0.383$ & $6.3\times10^{-13}$--$1.0\times10^{-10}$\\
\hline
\end{tabular}
\end{ruledtabular}
\end{table}

\subsection{Dualities of $\Dnl$}
\label{sec:dnldual}

Having established the invariance of $\Dnl$ under the Lorentz transformations~\eqref{eq:boost} in the gapped phases, we now examine its behavior under the dualities discussed in Sec.~\ref{sec:dualities}, which permute the branch points of the hyperelliptic curve~\cite{Ares2016}. Since $\Dnl$ is not additive over the single-particle entanglement modes, we must examine how these dualities affect the entire ordered Schmidt spectrum.

\paragraph{Reflection of the anisotropy.}
Since the reflection $\gamma\to-\gamma$ is implemented by local unitaries, as discussed in Sec.~\ref{sec:dualities}, which leave $\Dnl$ invariant by definition, $\Dnl(-\gamma,h)=\Dnl(\gamma,h)$ at every $\ell$.

\begin{figure*}[t]
\centering
\includegraphics[width=0.99\textwidth]{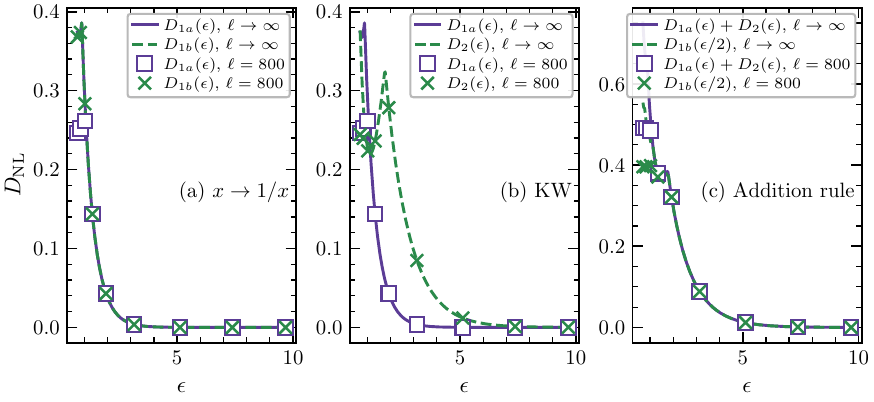}
\caption{Non-local magic $\Dnl$ for XY chains related by the dualities discussed in Sec.~\ref{sec:dnldual}. In all panels, $\varepsilon$ denotes the single-particle entanglement energy spacing parameter of the reference chain in region 1a. The curves are the analytical results for $\ell\to\infty$, while the symbols are the numerical results obtained from the two-point correlation matrix for the chain $a$ at fixed $\gamma_a=0.8$, for $\ell=800$. (a) Duality between regions 1a and 1b, under which $\Dnl$ is invariant in the limit $\ell\to\infty$. (b) Kramers--Wannier duality between regions 1a and 2, which generally relates chains with different values of $\Dnl$. (c) Comparison of $\Dnl^{a}+\Dnl^{2}$ for the two Kramers--Wannier dual chains with $\Dnl^{T}$ for the associated chain in region 1b with $\varepsilon_T=\varepsilon/2$. The inequality~\eqref{eq:Dsubadd} is saturated deep in the gapped phases but becomes strict upon approaching criticality. In all panels, finite-size effects become increasingly relevant as $\varepsilon\to0$, leading to deviations of the exact numerical data from the asymptotic curves.}
\label{fig:dnl-dual}
\end{figure*}

\paragraph{Duality between regions 1a and 1b.}
The map \eqref{eq:dualIb} sends $x\to1/x$ and preserves $\xi$, $\varepsilon$, and the zero mode. The spectra \eqref{eq:FIKTspec} and degeneracies \eqref{eq:FIKTdeg} of the two dual chains then coincide, and
\begin{equation}
\Dnl(\gamma_{b},h_{b})\simeq\Dnl(\gamma_{a},h_{a}).
\label{eq:dualIbD}
\end{equation}
We numerically check this identity in Fig.~\ref{fig:dnl-dual}(a) for a subsystem of $\ell=800$ sites. Although the identity holds exactly only in the limit $\ell\to\infty$, it is well satisfied deep in the gapped phases, where the correlation length is much smaller than $\ell$. As the critical lines are approached ($\varepsilon\to0$), the correlation length eventually exceeds $\ell$, and finite-size effects lead to deviations from this identity.

\paragraph{Duality between regions 1a and 2: Kramers--Wannier duality.}
The Kramers--Wannier duality \eqref{eq:KW} preserves $\tau$, $\xi$, and $\varepsilon$, but changes the characteristics of the theta function, as shown in Sec.~\ref{sec:dualities}, and, with them, the Schmidt values and degeneracies of Eqs.~\eqref{eq:FIKTspec} and \eqref{eq:FIKTdeg}. Hence both $S_{\infty}$ and the ratio $\mathcal G_{\sigma}$ in Eq.~\eqref{eq:Dsplit} change, and, as for the entanglement entropy \cite{Ares2016} and $\Mfnl$, the two dual chains generally have different values of $\Dnl$. We compare the two values in Fig.~\ref{fig:dnl-dual}(b).

\paragraph{Addition rule: the two Kramers--Wannier duals and region 1b.}
Although the two Kramers--Wannier dual chains have different values of $\Dnl$, their Schmidt spectra are related to that of a third chain $T$ in region 1b, as discussed in Sec.~\ref{sec:dualities}. We now examine the consequences of this relation for $\Dnl$. Since in the large-$\ell$ limit $\rho^{T}_{A}$ is isospectral to $\rho^{a}_{A}\otimes\rho^{2}_{A}$, every Schmidt value of $T$ is a product $\lambda^{a}_{i}\lambda^{2}_{j}$ of a Schmidt value of each dual chain.
The $rr'$ products of the $r$ largest Schmidt values of the chain in region 1a and the $r'$ largest Schmidt values of its dual in region 2 belong to the Schmidt spectrum of $T$, although not necessarily its largest ones, so that $F^{T}_{rr'}\ge F^{a}_{r}F^{2}_{r'}$ and
\begin{equation}
\Dnl^{T}\le\Dnl^{a}+\Dnl^{2}.
\label{eq:Dsubadd}
\end{equation}
The equality holds when $r^{*}_{T}=r^{*}_{a}r^{*}_{2}$ and the products of the largest Schmidt values of the two dual chains coincide with the $r^{*}_{T}$ largest Schmidt values of $T$. This condition is satisfied for sufficiently large $\varepsilon$, i.e., deep in the gapped phases.
In particular, for $1.12\lesssim\varepsilon\lesssim1.76$, we have $r_a^*=2$, $r_2^*=4$, and $r_T^*=8$. Immediately below $\varepsilon\lesssim1.12$, the optimal rank changes to  $r^{*}_{T}=16>r^{*}_{a}r^{*}_{2}$, and the inequality is strict. In Fig.~\ref{fig:dnl-dual}(c), we compare $\Dnl^{a}+\Dnl^{2}$ with $\Dnl^{T}$ as a function of $\varepsilon$ of the chain 1a for a subsystem of length $\ell=800$, observing this phenomenology. The two quantities coincide deep in the gapped phases, whereas below $\varepsilon\approx1.12$ they already separate in the $\ell\to\infty$ limit due to the strict inequality in Eq.~\eqref{eq:Dsubadd}; upon further approaching criticality ($\varepsilon\to0$), finite-size effects also cause the $\ell=800$ data to depart from their respective asymptotic curves. 

For the special case $\gamma_{a}=\gamma_2=1$, the relation between the reduced density matrices, $\rho^{T}_{A}=\rho^{a}_{A}\otimes\rho^{2}_{A}$, is exact also for finite subsystems~\cite{IgloiJuhasz2008}, provided that the subsystem in $T$ contains $2\ell$ sites and those in the two Ising chains contain $\ell$ sites each. Consequently, Eq.~\eqref{eq:Dsubadd} holds for any $\ell$ in this case.

\subsection{Critical lines: double-logarithmic scaling and M\"obius transformations}
\label{sec:dnlcrit}

We now turn to the critical lines, where the transformations discussed in the previous sections must be reconsidered. At criticality, the entanglement spectrum is dense and the conformal form of the moments of $\rho_A$ allows us to express $\Dnl$ in terms of the single parameter $b=S_{\infty}$ through Eq.~\eqref{eq:DCL}. To determine the asymptotic behavior of $\Dnl$ and its transformation properties, we therefore first examine the min-entropy, obtained from the $\alpha\to\infty$ limit of the R\'enyi entropies. The expansion of $S_{\alpha}$ along the critical lines has the same structure as Eq.~\eqref{eq:scaling}, with the universal coefficients $\bfnl$ and $\Bfnl$ replaced by $(\alpha+1)/(12\alpha)$ and $I_{\alpha}$, respectively. The latter is given by~\cite{Ares2017}
\begin{equation}
I_{\alpha}=\frac{1}{2\pi i(1-\alpha)}\int_{-1}^{1}d\lambda\,\frac{d\ln F_{\alpha}}{d\lambda}\,\ln\frac{\Gamma\big(\frac12-i\omega(\lambda)\big)}{\Gamma\big(\frac12+i\omega(\lambda)\big)},
\label{eq:Ialpha}
\end{equation}
where $F_{\alpha}(\lambda)=\big(\frac{1+\lambda}{2}\big)^{\alpha}+\big(\frac{1-\lambda}{2}\big)^{\alpha}$ and $\omega(\lambda)$ is defined in Eq.~\eqref{eq:Bfnl}. In the limit $\alpha\to\infty$, the coefficient of the logarithmic term becomes $\beta_{\infty}=1/12$, while the R\'enyi entropy weight reduces to  $(1-\alpha)^{-1}\ln F_\alpha(\lambda)\to -\ln[(1+|\lambda|)/2]$. Thus, taking into account the symmetry $\lambda\to-\lambda$,
\begin{equation}
\frac{1}{1-\alpha}\,\frac{d\ln F_{\alpha}}{d\lambda}\ \xrightarrow{\alpha\to\infty}\ -\frac{\operatorname{sgn}\lambda}{1+|\lambda|}.
\end{equation}
The left-hand side of this equation is bounded by $\alpha/(\alpha-1)$ since $|d\ln F_\alpha/d\lambda|\leq \alpha$ and the logarithm of the ratio of $\Gamma$ functions is integrable. Therefore, by dominated convergence, the limit $\alpha\to\infty$ can be taken inside the integral in Eq.~\eqref{eq:Ialpha}. Since $\omega(-\lambda)=-\omega(\lambda)$, the integrand is even, and we finally obtain
\begin{equation}
B_{\infty}\equiv I_{\infty}=\frac{2}{\pi}\int_{0}^{1}\frac{d\lambda}{1+\lambda}\,{\rm Im}\ln\Gamma\Big(\frac12+i\omega(\lambda)\Big)=0.1398501\ldots
\label{eq:binfcharge}
\end{equation}
Thus, $b$ obeys an expansion of the form \eqref{eq:scaling}, with $\bfnl$ and $\Bfnl$ replaced by $\beta_{\infty}$ and $B_{\infty}$, respectively,
\begin{equation}\label{eq:bcrit}
b=\frac{R}{12}\ln\ell+RB_\infty
+\Phi_\infty(h,\gamma)+\cdots,
\end{equation}
where $\Phi_\infty$ is the coupling-dependent contribution to the min-entropy. Substituting this expression in Eq.~\eqref{eq:DCLasym_main}, we obtain
\begin{equation}
\Dnl
=\frac12\ln\left(\frac{\pi R}{48}\ln\ell\right)+\frac12\ln\left(
1+\frac{12B_\infty+12\Phi_\infty/R}{\ln\ell}
\right)+\cdots
\label{eq:DNLcritR}
\end{equation}
Within this approximation, both the universal constant $B_\infty$ and the coupling-dependent contribution $\Phi_\infty$ enter $\Dnl$ at subleading order, as $1/\ln\ell$. As we will see below, retaining these contributions in $b$ and evaluating the full conformal expression $\Dcl(b)$ allows us to accurately describe the behavior of $\Dnl$ even for relatively small subsystem lengths.

\paragraph{Breaking of M\"obius invariance.} 
Under the Lorentz transformations~\eqref{eq:boost}, $b$ transforms as $\Mfnl$ in Eq.~\eqref{eq:anomaly}, with $\bfnl$ replaced by $\beta_{\infty}=1/12$,
\begin{equation}
b'(\ell)=b(\ell)+\frac{1}{12}
\sum_{\kappa=1}^{R}\ln\bigg|\frac{\partial u'_{\kappa}}{\partial u_{\kappa}}\bigg|.
\end{equation}
This is a particular case of the transformation law found in Ref.~\cite{Ares2017} for any R\'enyi entropy.
Since $b$ grows as $\beta_{\infty}R\ln\ell$, the change induced by a Lorentz transformation can be accounted for by a rescaling of the subsystem length. Therefore, given that $\Dnl\simeq\Dcl(b)$ at criticality, we obtain
\begin{equation}
\Dnl'(\ell)\simeq \Dnl(\ell_{\rm eff}),\qquad
\ell_{\rm eff}=\ell\prod_{\kappa=1}^{R}\Big|\frac{\partial u'_{\kappa}}{\partial u_{\kappa}}\Big|^{1/R}.
\label{eq:Leff}
\end{equation}
In other words, the non-local magic of the transformed critical chain coincides with that of the original chain evaluated at an effective subsystem length $\ell_{\rm eff}$. The transformation thus amounts to a rescaling of the subsystem length without altering the functional form of $\Dnl$.

We can now use these transformation properties to determine the dependence of $\Dnl$ on the couplings along the XX and Ising critical lines, following the same reasoning as for $\Mfnl$ in Sec.~\ref{sec:critical}. On the XX line, the dependence of $b$, and consequently of $\Dnl$, on the magnetic field $h$ follows directly from the Fisher--Hartwig expansion. The two pinchings at the Fermi points $u_{1,2}=e^{\pm ik_F}$, with $\cos k_F=h$, give rise to the contribution $\beta_{\infty}\ln(4\sin^{2}k_F)$. In analogy with Eq.~\eqref{eq:XXline}, we thus obtain
\begin{equation}
b\big|_{\gamma=0}=\frac16\ln\big(2\ell\sqrt{1-h^{2}}\big)+2B_{\infty}+O(1/\ln\ell).
\label{eq:bcritXX}
\end{equation}
Substituting this expression into Eq.~\eqref{eq:DCLasym_main}, we find
\begin{equation}
\Dnl\big|_{\gamma=0}\simeq\frac12\ln\Big[\frac{\pi}{24}\ln\big(2\ell\sqrt{1-h^{2}}\big)\Big].
\label{eq:DNLcritXX}
\end{equation}
On the Ising line, we proceed as in the calculation of $\Mfnl$ in Sec.~\ref{sec:critical}. We first determine $b$ at $\gamma=1$ using the exact relation between the entanglement spectra of the critical Ising chain and the XX chain at $h=0$, which implies
\begin{equation}
b(\ell)\big|_{h=1,\gamma=1}=\frac{1}{2} b(2\ell)\big|_{h=0,\gamma=0}
=\frac{1}{12}\ln(4\ell)+B_\infty+\cdots.
\end{equation}
Under the matching assumption~\eqref{eq:assumptionC}, the anisotropy dependence follows from the transformation law for $b$, which, taking $\gamma=1$ as the reference point, amounts to the rescaling $\ell_{\rm eff}=\gamma\ell$. We thus obtain
\begin{equation}
b\big|_{h=1}=\frac1{12}\ln(4\gamma\ell)+B_\infty+O(1/\ln\ell),
\label{eq:bcritIsing}
\end{equation}
and hence, using Eq.~\eqref{eq:DCLasym_main},
\begin{equation}
\Dnl\big|_{h=1}\simeq\frac12\ln\Big[\frac{\pi}{48}\ln(4\gamma\ell)\Big].
\label{eq:DNLcritIsing}
\end{equation}
Within the conformal approximation $\Dnl\simeq\Dcl$, $\Dnl$ is therefore constant along lines of constant $\gamma\ell$ on the Ising critical line and constant $\ell\sin k_F$ on the XX critical line.  In both cases, the double-logarithmic growth of $\Dnl$ is the one predicted for critical chains in Ref.~\cite{Sierant2026}, here with effective lengths $4\gamma\ell$ and $2\ell\sin k_F$, and is consistent with critical free-fermion ground states being universal embezzlers of entanglement~\cite{vanLuijk2024,Sierant2026}. The non-local SRE $M_2^{\rm NL}$ of the critical Ising chain also grows double-logarithmically, as $\tfrac32\ln\ln\ell$~\cite{SierantSpectral2026}, so that restricting the minimization to local Gaussian unitaries changes the critical growth from double-logarithmic to logarithmic~\cite{SierantSpectral2026,Iannotti2026}.

\begin{figure}[t]
\centering
\includegraphics[width=0.65\columnwidth]{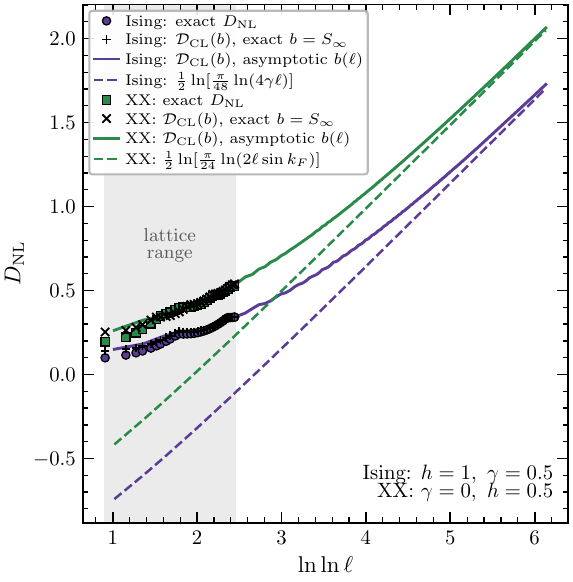}
\caption{Non-local magic $\Dnl$ as a function of $\ln\ln\ell$ on the Ising critical line ($h=1$, $\gamma=0.5$, purple) and on the XX critical line ($\gamma=0$, $h=0.5$, green). The filled symbols are the numerical results obtained from the two-point correlation matrix with the algorithm of Ref.~\cite{SierantSpectral2026}, and the shaded area indicates the range of subsystem lengths accessible to our numerical calculations. The crosses correspond to the conformal expression $\Dcl(b)$ in Eq.~\eqref{eq:DCL}, evaluated with the exact min-entropy $b=S_\infty$, while the solid curves are obtained using the asymptotic expressions for $b$ in Eqs.~\eqref{eq:bcritXX} and \eqref{eq:bcritIsing}. The dashed lines are the leading large-$b$ expressions~\eqref{eq:DNLcritXX} and~\eqref{eq:DNLcritIsing}. As $\ell\to\infty$, the slopes of both dashed curves approach $1/2$ and they differ asymptotically by $\tfrac12\ln2$, since the central charge of the XX chain is twice that of the critical Ising chain.}
\label{fig:dnl-crit}
\end{figure}

In Fig.~\ref{fig:dnl-crit}, we plot $\Dnl$ as a function of $\ln\ln\ell$ for two points on the Ising and XX critical lines. We compare the numerical results obtained from the two-point correlation matrix with the algorithm of Ref.~\cite{SierantSpectral2026} for $12\le\ell\le10^{5}$ (filled symbols) with the conformal expression $\Dcl(b)$ in Eq.~\eqref{eq:DCL}, evaluated both with the exact min-entropy $b=S_\infty$ (crosses) and with the asymptotic expressions for $b$ derived in Eq.~\eqref{eq:bcrit} (solid curves). In both cases, the conformal expression reproduces the numerical results remarkably well, even for relatively small subsystem lengths. In particular, replacing the exact min-entropy with its asymptotic expression~\eqref{eq:bcrit}, which includes both the universal constant $B_\infty$ and the coupling-dependent contribution $\Phi_\infty$, has little effect on the agreement with the numerical data.

In contrast, the leading large-$b$ expressions for $\Dnl$ in Eqs.~\eqref{eq:DNLcritXX} and~\eqref{eq:DNLcritIsing} for the XX and Ising critical lines, respectively (dashed lines), deviate substantially from the numerical results for the subsystem lengths accessible to our calculations. The conformal expression $\Dcl(b)$, evaluated using the asymptotic expansion~\eqref{eq:bcrit} for $b$, approaches these limiting forms only for much larger values of $\ell$, illustrating how difficult it is to observe the double-logarithmic growth directly in numerical calculations. The good agreement between the numerical data and the full conformal expression thus provides further support for the predicted double-logarithmic scaling. In this limit, $\Dnl$ grows linearly with $\ln\ln\ell$, with the same slope $1/2$ on both critical lines, while the two curves differ asymptotically by $\tfrac12\ln2$, reflecting the different number of pinchings of the Riemann surface and, equivalently, the different central charges of the corresponding CFTs.

\section{Conclusions}
\label{sec:discussion}

In this work, we have studied the relation between the geometric structure of the entanglement spectrum and non-local magic in fermionic Gaussian systems, considering both the non-local magic $\Dnl$ and its fermionic Gaussian-restricted counterpart $\Mfnl$. Since both quantities, like the R\'enyi entanglement entropies, are determined by the entanglement spectrum, they inherit its invariance under M\"obius transformations in the gapped regime~\cite{Ares2016, Ares2017}. The ground state of the XY spin chain provides a particularly simple setting in which to investigate the consequences of this invariance. 

In the gapped phases of the XY chain, we have shown that both $\Mfnl$ and $\Dnl$ depend asymptotically on the couplings only through the M\"obius-invariant cross ratio $x$ of the four branch points of a Riemann surface determined by the two-point correlation matrix. Both non-local magic measures are therefore constant along the same conics in the phase diagram as the entanglement entropy. Despite this common invariance, the two measures exhibit qualitatively different behavior. While $\Mfnl$ is a smooth function of $x$ within each gapped region and admits a closed-form expression in terms of Jacobi theta functions, $\Dnl$ exhibits nonanalyticities associated with changes in the optimal dyadic rank. Remarkably, the boundaries between regions with different optimal dyadic ranks are themselves conics of constant entanglement entropy and non-local magic. We have also studied the dualities of the XY chain that preserve the complex structure of the underlying Riemann surface. Both measures of non-local magic are invariant under the duality between the two ordered regions but generally change under the Kramers--Wannier duality. The addition rule relating the entanglement entropies of two Kramers--Wannier dual chains to that of a third XY chain extends to $\Mfnl$. For $\Dnl$, the addition rule holds deep in the gapped phases but becomes an inequality closer to criticality.

Along the critical lines, pairs of branch points merge on the unit circle, causing the associated Riemann surface to pinch. As a result, the M\"obius transformations no longer leave the non-local magic invariant. We have determined the transformation properties of both measures and used them to obtain their dependence on the couplings along the Ising and XX critical lines. As for the R\'enyi entanglement entropies, the effect of these transformations amounts to an effective rescaling of the subsystem length. While each pinching of the Riemann surface contributes a universal coefficient $\beta_{\rm FNL}$ to the logarithmic growth of $\Mfnl$, $\Dnl$ grows double-logarithmically with the same coefficient on both critical lines. Although the coupling-dependent contributions enter $\Dnl$ at subleading order, retaining them  yields very good agreement with the exact numerical results for the accessible subsystem lengths. This provides indirect confirmation of the predicted double-logarithmic scaling, which can only be observed directly at subsystem lengths beyond those accessible to exact numerical calculations.

A natural extension of this work is to consider quadratic fermionic Hamiltonians with longer-range couplings, for which the associated Riemann surface has higher genus, and to investigate the relations between non-local magic in chains connected by transformations that preserve that surface~\cite{Ares2016, Ares2017}. 
It would also be interesting to investigate whether the nonanalyticities of $D_{\mathrm{NL}}$ associated with changes in the optimal dyadic rank are a generic feature of fermionic Gaussian states, and whether the corresponding boundaries in parameter space can be characterized by geometric invariants of the entanglement spectrum.
Another open question concerns the crossover between the gapped and critical regimes, where the subsystem length $\ell$ is comparable to the correlation length. Universal scaling functions for this crossover have recently been obtained for the stabilizer R\'enyi entropy~\cite{HoshinoAshida2026,Khasseh2026}. It would also be desirable to find a field-theoretical interpretation of the universal coefficient $\beta_{\rm FNL}$, analogous to the description of the R\'enyi entanglement entropies in terms of twist fields~\cite{CalabreseCardy2004,CardyCastroDoyon2008,CalabreseCardy2009,Horv_th_2020}, and to go beyond the bounds~\eqref{eq:DNLbound} for the stabilizer R\'enyi entropy minimized over all local unitaries, whose double-logarithmic behavior at the Ising critical point was identified in Ref.~\cite{SierantSpectral2026}.
Finally, it remains to be explored whether similar geometric structures can be identified in the entanglement spectrum of interacting systems~\cite{Ercolessi2013}.

A last interesting direction is to investigate whether these geometric symmetries have any counterpart out of equilibrium. A particularly promising setting is provided by local quantum quenches, where in critical systems the time-dependent entanglement spectrum is still constrained by low-energy conformal field theory \cite{Calabrese_2007,Eisler_2008,Stephan_2011}. It would be interesting to understand whether remnants of the ground-state Möbius symmetries survive in this dynamical setting.

\begin{acknowledgments}
We thank Piotr Sierant, Sara Murciano, Beatrice Magni, Daniele Iannotti, Riccardo Travaglino, and Pedro R. Nic\'acio Falc\~ao for related collaborations and insightful discussions. 
S.A. acknowledges support from the Alexander von Humboldt Foundation as a Humboldt postdoctoral fellow. X.T. acknowledges support from DFG Emmy Noether Programme proposal
``Digital Quantum Matter Out-of-Equilibrium'' No. 560726973, DFG under
Germany's Excellence Strategy -- Cluster of Excellence Matter and Light for
Quantum Computing (ML4Q) EXC 2004/2 -- 390534769, and DFG Collaborative
Research Center (CRC) 183 Project No. 277101999 -- project B01. F.A. and P.C. acknowledge financial support from the European Commission through the ERC-AdG grant MOSE No.\ 101199196. F.A. acknowledges support from the grant RYC2024-050650-I, funded by MICIU/AEI/10.13039/501100011033 and FSE+, from the grants PID2024-160228NB-I00, funded by MICIU/AEI/10.13039/501100011033 and ERDF - A way of making Europe, and DGA-FSE 2026-E21-26R, funded by the Government of Arag\'on, Spain, and from the European Union NextGeneration EU Recovery and Resilience Program on Astrof\'isica y F\'isica de Altas Energ\'ias CEFCA-CAPA-ITAINNOVA.

\textbf{AI statement.---} We acknowledge the use of Gemini 4 Neon (Google Antigravity) to support editing, Claude Opus 5.5 (Anthropic) for code documentation and optimization, and Astra 6.2 (OpenAI) and Fable 5.2 (Anthropic) for a pre-submission review of the manuscript's derivations, consistency, and mathematical rigor.
All analytical derivations, numerical calculations, and scientific conclusions were developed and independently verified by the authors, who critically reviewed all AI-assisted text, code, and feedback and take full responsibility for the entire content of this manuscript.

\textbf{Code and data availability.---} The code and data supporting this work will be made publicly available on Zenodo upon publication.
\end{acknowledgments}

\appendix

\section{Closed-form expressions for fermionic non-local magic}
\label{app:theta}

In this appendix, we derive the closed-form expressions~\eqref{eq:regional} and~\eqref{eq:thetaclosed} for the fermionic non-local magic by expressing the products over the single-particle entanglement energies in terms of Jacobi theta functions. We use the nome $q=e^{-\varepsilon}$ and the theta-function convention $\vartheta_\sigma(z,q)$.

\subsection{Region 2}
\label{app:theta3}

In region 2, the single-particle entanglement energies are $\epsilon_l=(2l+1)\varepsilon$, with $l=0,1,\ldots$, so that $t_l=e^{-\epsilon_l}=q^{2l+1}$. Using the factorization~\eqref{eq:factorization}, the fermionic non-local magic~\eqref{eq:weight} can be written as
\begin{equation}
    \Mfnl=-2\ln\prod_{l=0}^{\infty}
    \frac{(t_l^2+e^{2iz^{*}})(t_l^2+e^{-2iz^{*}})}
    {(1+t_l)^4}.
\end{equation}
The numerator and denominator can be expressed in terms of Jacobi theta functions using their infinite-product representations. To evaluate the numerator, we use the Jacobi triple-product identity~\cite{DLMF,Igusa1972}
\begin{equation}
    \vartheta_3(z,q)=(q^2;q^2)_\infty
    \prod_{n=1}^{\infty}
    \left(1+2q^{2n-1}\cos 2z+q^{4n-2}\right),
\end{equation}
where $(a;p)_{\infty}$ is the $q$-Pochhammer symbol of Sec.~\ref{sec:gapped}. Since $t_l=q^{2l+1}$, applying this identity with argument
$z=z^{*}$ and nome $q^2$ gives
\begin{equation}
    \prod_{l=0}^{\infty}
    (t_l^2+e^{2iz^{*}})(t_l^2+e^{-2iz^{*}})
    =\frac{\vartheta_3(z^{*},q^2)}
    {(q^4;q^4)_\infty}.
\end{equation}
For the denominator, the same identity evaluated at $z=0$ gives
\begin{equation}
    \prod_{l=0}^{\infty}(1+t_l)^4
    =\frac{\vartheta_3(0,q)^2}
    {(q^2;q^2)_\infty^2}.
\end{equation}
Combining these results, we obtain
\begin{equation}
    \prod_{l=0}^{\infty}
    \frac{(t_l^2+e^{2iz^{*}})(t_l^2+e^{-2iz^{*}})}
    {(1+t_l)^4}=
    \frac{\vartheta_3(z^{*},q^2)(q^2;q^2)_\infty^2}
    {\vartheta_3(0,q)^2(q^4;q^4)_\infty},
\end{equation}
which yields Eq.~\eqref{eq:thetaclosed} with $\sigma=3$.

\subsection{Regions 1a and 1b}
\label{app:theta2}

In regions 1a and 1b, the zero mode does not contribute to the
non-local magic, and for $l\geq 1$ we have $t_l=q^{2l}$. The fermionic non-local magic can therefore be expressed in
terms of a product involving only even powers of the nome $q$,
\begin{equation}
    \Mfnl=-2\ln\prod_{l=1}^{\infty}
    \frac{(q^{4l}+e^{2iz^{*}})(q^{4l}+e^{-2iz^{*}})}
    {(1+q^{2l})^4}.
\end{equation}
The numerator can be rewritten as
\begin{equation}
\prod_{l\ge1}\big(1+2q^{4l}\cos2z_{*}+q^{8l}\big)
=\frac{\vartheta_{2}(z_{*},q^{2})}{2q^{1/2}\cos z_{*}\,(q^{4};q^{4})_{\infty}},
\label{eq:theta2num}
\end{equation}
where we have used the product representation of $\vartheta_{2}$ \cite{DLMF},
\begin{equation}
\vartheta_{2}(z,p)=2p^{1/4}\cos z\,(p^{2};p^{2})_{\infty}\prod_{n\ge1}\big(1+2p^{2n}\cos2z+p^{4n}\big),
\label{eq:theta2prod}
\end{equation}
at $p=q^{2}$ and $z=z^*$.
Similarly, the denominator reads
\begin{equation}
\prod_{l\ge1}(1+q^{2l})^{4}=(-q^{2};q^{2})_{\infty}^{4}
=\frac{\vartheta_{2}(0,q)^{2}}{4q^{1/2}\,(q^{2};q^{2})_{\infty}^{2}},
\end{equation}
where we have used Eq.~\eqref{eq:theta2prod} at $z=0$ and $p=q$. Taking into account that $\cos z_{*}=2$, we are left with
\begin{equation}
\prod_{l=1}^{\infty}\frac{(q^{4l}+e^{2iz^{*}})(q^{4l}+e^{-2iz^{*}})}
    {(1+q^{2l})^4}
=\frac{\vartheta_{2}(z_{*},q^{2})\,(q^{2};q^{2})_{\infty}^{2}}
{(q^{4};q^{4})_{\infty}\,\vartheta_{2}(0,q)^{2}},
\end{equation}
which gives Eq.~\eqref{eq:thetaclosed} with $\sigma=2$.

\section{Universal logarithmic coefficient of the fermionic non-local magic}
\label{app:beta}

At criticality, each pinching of the Riemann surface gives rise to a jump discontinuity in the symbol of the correlation matrix. Applying the generalized Fisher--Hartwig conjecture for block
Toeplitz determinants to the characteristic polynomial of $i\Gamma_A$, we can determine the contribution of each discontinuity to the term proportional to $\ln\ell$ in the fermionic non-local magic. Each discontinuity contributes with a term $\beta_{\rm FNL}\ln\ell$, where~\cite{Iannotti2026}
\begin{equation}
\bfnl=\frac{2}{\pi^{2}}\int_{0}^{\infty}w(\tanh\varphi)\,d\varphi .
\label{eq:betaintegral}
\end{equation}
Using the factorization~\eqref{eq:factorization}, we can write
\begin{equation}
    w(\tanh\varphi)=-
    \ln\left[
    \frac{(1+ae^{-4\varphi})(1+a^{-1}e^{-4\varphi})}
    {(1+e^{-2\varphi})^4}
    \right],
\end{equation}
where $a=7-4\sqrt{3}$. The integral can be evaluated using
the identity
\begin{equation}
    \int_0^\infty\ln(1+ye^{-c\varphi})\,d\varphi
    =-\frac{1}{c}\operatorname{Li}_2(-y),
    \qquad c>0,
\end{equation}
where ${\rm Li}_2(z)$ is the dilogarithm, which gives
\begin{equation}
    \beta_{\rm FNL}
    =\frac{\operatorname{Li}_2(-a)
    +\operatorname{Li}_2(-a^{-1})
    -8\operatorname{Li}_2(-1)}
    {2\pi^2}.
\end{equation}
Finally, using the inversion identity of the dilogarithm,
\begin{equation}
    \operatorname{Li}_2(-a)+\operatorname{Li}_2(-a^{-1})
    =-\frac{\pi^2}{6}-\frac{1}{2}\ln^2 a,
\end{equation}
and $\operatorname{Li}_2(-1)=-\pi^2/12$, we obtain
\begin{equation}
    \beta_{\rm FNL}
    =\frac{\pi^2-\ln^2(7-4\sqrt{3})}{4\pi^2},
\end{equation}
which is Eq.~\eqref{eq:betaclosed}.

The same coefficient determines the divergence of the
fermionic non-local magic upon approaching the critical
lines from the gapped regions. Indeed, as $\varepsilon\to0$ ($\xi\to 1$),
the single-particle entanglement energies become dense,
and the sums in Eq.~\eqref{eq:laddersum} are Riemann sums of step $\varepsilon$ (midpoint rule in region 2 and, since $w(0)=0$, trapezoidal rule in regions 1a and 1b, both with $O(\varepsilon^2)$ error for the integral), giving
\begin{equation}\label{eq:mnl_div_crit}
    \Mfnl=\frac{2}{\varepsilon}
    \int_0^\infty w(\tanh\varphi)\,d\varphi+O(\varepsilon).
\end{equation}
Using the asymptotic behavior of the complete elliptic integrals as $\xi\to1$ ($\xi'\to0)$~\cite{DLMF},
\begin{equation}
\begin{split}
    \K(\xi')&=\frac{\pi}{2}+O(\xi'^2),\\
    \K(\xi)&=\ln\frac{4}{\xi'}
    +O(\xi'^2|\ln\xi'|),
\end{split}
\end{equation}
we have
\begin{equation}
    \varepsilon\simeq
    \frac{\pi^2}{\ln(16/(1-\xi^2))}.
\end{equation}
Inserting this result in Eq.~\eqref{eq:mnl_div_crit}, we obtain
\begin{equation}
    \Mfnl=\beta_{\rm FNL}
    \ln\frac{16}{1-\xi^2}+o(1).
\end{equation}
When approaching the Ising critical line ($h\to1$),
$1-\xi^2$ vanishes linearly in $|1-h|$, whereas when
approaching the XX critical line ($\gamma\to0$), it
vanishes quadratically in $\gamma$. Consequently, the
leading divergences of the fermionic non-local magic are
\begin{equation}
    \Mfnl\simeq
    \begin{cases}
        -\beta_{\rm FNL}\ln|1-h|, & h\to1,\\
        -2\beta_{\rm FNL}\ln\gamma, & \gamma\to0.
    \end{cases}
\end{equation}
Thus, as at criticality, each pinching of the Riemann surface
contributes a factor $\beta_{\rm FNL}$ to the coefficient
of the logarithmic divergence.

\section{M\"obius transformations at criticality}
\label{app:anomaly}

Following Ref.~\cite{Ares2017}, we examine the transformation properties of the fermionic non-local magic at criticality by considering the limit in which pairs of branch points $z_{j_\kappa}$ and $\bar z_{j_\kappa}^{-1}$ approach a common
point $u_\kappa$ on the unit circle, with $\kappa=1,\ldots,R$. As shown in Appendix~\ref{app:beta}, each pinching of the Riemann surface
gives rise to a logarithmic divergence with coefficient
$\beta_{\rm FNL}$. Therefore, in this limit,
\begin{equation}
\Mfnl=-\bfnl\sum_{\kappa=1}^{R}\ln\big|z_{j_{\kappa}}-\bar z_{j_{\kappa}}^{-1}\big|
+K(\underline u)+\cdots,
\label{eq:Mdiv}
\end{equation}
where $K(\underline u)$ is the finite contribution as the
branch points merge on the unit circle. 

Since the Lorentz transformations~\eqref{eq:boost} commute
with complex conjugation and inversion, the transformed
branch points preserve the same reflection structure.
In the limit $z_{j_\kappa}\to u_\kappa$, the pinching
distances transform as
\begin{equation}
    |z'_{j_\kappa}-\bar z_{j_\kappa}'^{-1}|
    \simeq
    \left|\frac{\partial u'_\kappa}{\partial u_\kappa}\right|
    |z_{j_\kappa}-\bar z_{j_\kappa}^{-1}|.
\end{equation}
The invariance of $\Mfnl$ under these transformations in
the gapped regime then implies
\begin{equation}
    K'(\underline u')=K(\underline u)
    +\beta_{\rm FNL}\sum_{\kappa=1}^{R}
    \ln\left|\frac{\partial u'_\kappa}{\partial u_\kappa}\right|.
\end{equation}
On the other hand, at criticality, $\Mfnl$ diverges with the subsystem length $\ell$,
\begin{equation}
    \Mfnl(\underline{u})
    =\beta_{\rm FNL}R\ln\ell
    +RB_{\rm FNL}+\Phi(\underline{u};h,\gamma)+o(1).
\end{equation}
The logarithmic term has the same form as in the divergent term in Eq.~\eqref{eq:Mdiv} if each distance
$|z_{j_\kappa}-\bar z_{j_\kappa}^{-1}|$
is replaced by $\ell^{-1}$.
Following Ref.~\cite{Ares2017}, we assume that the
difference between the finite terms in the two expansions
is invariant under M\"obius transformations, i.e.,
\begin{equation}\label{eq:assumptionC}
    K'(\underline{u}')-\Phi'(\underline{u}')
    =K(\underline{u})-\Phi(\underline{u}).
\end{equation}
Under this assumption, $\Phi$ obeys the same transformation
law as $K$, and we obtain
\begin{equation}
    {\Mfnl}'(\underline{u}';\ell)-\Mfnl(\underline{u};\ell)
    =\beta_{\rm FNL}\sum_{\kappa=1}^{R}
    \ln\left|\frac{\partial u'_\kappa}{\partial u_\kappa}\right|
    +\cdots,
\end{equation}
which is Eq.~\eqref{eq:anomaly}. It has the same form as the transformation law of R\'enyi entanglement entropies in Ref.~\cite{Ares2017}, with $(\alpha+1)/(12\alpha)$ replaced by $\bfnl$.

\section{The conformal form of \texorpdfstring{$\Dnl$}{DNL}}
\label{app:DNLCL}

In this appendix, we derive Eq.~\eqref{eq:DCL}. Within the conformal approximation, the moments of the reduced density matrix are given by
$\Tr\rho_A^\alpha=e^{-b(\alpha-1/\alpha)}$~\cite{CalabreseCardy2004, CalabreseCardy2009}.
Writing the Schmidt probabilities as $\lambda=p_1e^{-s}$,
where $p_1=e^{-b}$ is the largest one and $s\geq0$, the corresponding counting
function can be obtained from the moments by Laplace
inversion~\cite{CalabreseLefevre2008}
\begin{equation}
n(s)=\#\{\lambda\ge p_{1}e^{-s}\}=I_{0}\big(2\sqrt{bs}\big),
\label{eq:CLcountApp}
\end{equation}
where $I_{0}$ is the modified Bessel function  of order zero (see also Ref. \cite{Alba_2017} to deal with possible degeneracies). The $r$ largest Schmidt values are those with $s\le s_{r}$, where $n(s_{r})=r$, and the sum of their amplitudes is $\sum_{j\le r}\sqrt{p_{j}}=\sqrt{p_{1}}\,\mathcal A(s_{r})$, with
\begin{equation}\label{eq:A_s_app}
\mathcal A(s)=1+\int_{0^{+}}^{s}e^{-u/2}\,dn(u)
=e^{-s/2}n(s)+\int_{0}^{\sqrt s}y\,e^{-y^{2}/2}I_{0}\big(2\sqrt b\,y\big)\,dy.
\end{equation}
The second equality here follows from an integration by parts and the change of variables $u=y^{2}$. The remaining integral is a $Q$-Marcum function, 
\begin{equation}
Q_{1}(\alpha,\beta)=\int_{\beta}^{\infty}y\,e^{-(y^{2}+\alpha^{2})/2}I_{0}(\alpha y)\,dy. 
\end{equation}
In our case, $\alpha=2\sqrt b$ and Eq.~\eqref{eq:A_s_app} can be rewritten as
\begin{equation}
\mathcal A(s)=e^{-s/2}I_{0}\big(2\sqrt{bs}\big)+e^{2b}\Big[1-Q_{1}\big(2\sqrt b,\sqrt s\big)\Big],
\end{equation}
which satisfies $\mathcal A(\infty)=e^{2b}=\Tr\rho_{A}^{1/2}/\sqrt{p_{1}}$. For a given dyadic rank $r=2^k$, the cutoff $s_k$ is
determined by the condition $n(s_k)=I_0(2\sqrt{bs_k})=2^k$.
The corresponding fidelity is
$F_{2^k}=p_1\mathcal A(s_k)^2/2^k$.
Substituting the above expression for $\mathcal A(s_k)$
and maximizing the fidelity over $k$, we obtain
Eq.~\eqref{eq:DCL}.

\paragraph{Asymptotic form.} We now determine the asymptotic behavior of $\Dcl(b)$
for large subsystem lengths. On the critical lines, $b$ grows logarithmically with the subsystem length,
$b\simeq\beta_{\infty}R\ln\ell$, cf.~Eq.~\eqref{eq:bcrit}.
The limit $\ell\to\infty$ therefore corresponds to
$b\to\infty$. To study this limit, we consider the
probability distribution of the many-body entanglement
energies,
\begin{equation}
    P(E)=\sum_j p_j\delta(E+\ln p_j).
\end{equation}
As explained in Sec.~\ref{sec:linstat}, when this distribution is smooth on the scale of $\ln2$,
the non-local magic is approximately
given by $\Dnl\simeq-\ln(4P_{\max})$, where
$P_{\max}$ is the maximum of $P(E)$.
We will show that, within the conformal approximation,
$P(E)$ approaches a Gaussian as $b\to\infty$, which
allows us to determine its maximum analytically. To this end, we consider the cumulant generating function
of the many-body entanglement energies,
\begin{equation}
\begin{split}
    \ln\langle e^{n E}\rangle&=\ln\Tr\rho_A^{1-n}=-b\big[(1-n)-(1-n)^{-1}\big]\\
    &=b(2n+n^2+n^3+\cdots),
\end{split}
\end{equation}
where the second equality follows from the conformal
expression for the moments of $\rho_A$. From this
expansion, we obtain the cumulants
\begin{equation}
    \kappa_1=2b,\qquad
    \kappa_m=m!\,b,\quad m\geq2.
\end{equation}
The standardized cumulants of order $m>2$ vanish in the
limit $b\to\infty$,
\begin{equation}
    \frac{\kappa_m}{\kappa_2^{m/2}}
    =\frac{m!}{2^{m/2}}b^{1-m/2}\longrightarrow0.
\end{equation}
The distribution $P(E)$ thus approaches a Gaussian with
mean $2b$ and variance $C=2b$.
Its maximum is therefore asymptotically given by
$P_{\max}\simeq 1/\sqrt{2\pi C}$. Ref.~\cite{AdityaNLMSpreading2026} showed that $\Dnl\simeq\frac12\ln(\pi C/8)$, which gives
\begin{equation}
    \Dcl(b)\simeq\frac12\ln\left(\frac{\pi b}{4}\right).
\end{equation}
This is the result in Eq.~\eqref{eq:DCLasym_main}.

\bibliographystyle{jsty3-author}
\bibliography{ref}

\end{document}